\documentclass[twocolumn,resetfootnote,twocolappendix]{aastex702}\usepackage{esint}

\shorttitle{Does the Jet of M87* Precess or Wobble?}
\shortauthors{Van Gerpen et al.}

\begin{document}

\title{Does the Jet of M87* Precess or Wobble?}

\author[0009-0000-5266-5002]{Grant Van Gerpen}
\affiliation{Center for Relativistic Astrophysics, Georgia Institute of Technology, Howey Physics Bldg, 837 State St NW, Atlanta, GA 30332, USA}
\email[show]{ggerpen3@gatech.edu}

\author[0000-0001-5320-9578]{Christopher~J.~Bambic}
\affiliation{Center for Relativistic Astrophysics, Georgia Institute of Technology, Howey Physics Bldg, 837 State St NW, Atlanta, GA 30332, USA}
\email{cbambic3@gatech.edu}

\author[0000-0003-4475-9345]{Matthew~T.~P.~Liska}
\affiliation{Center for Relativistic Astrophysics, Georgia Institute of Technology, Howey Physics Bldg, 837 State St NW, Atlanta, GA 30332, USA}
\email{mliska3@gatech.edu}
\correspondingauthor{Grant Van Gerpen}

\begin{abstract}
The position angle (PA) of the M87 jet, observed with very long baseline interferometry, oscillates with a peak-to-peak amplitude of approximately $10^\circ$ and a period of approximately 11~yr, a variation interpreted as Lense--Thirring precession of a misaligned accretion disk. Even when the accretion flow is aligned with the black hole spin, a jet can wobble, changing its direction stochastically. We test whether such a wobble can produce the observed variation using two general relativistic magnetohydrodynamic simulations of aligned flows around rapidly spinning black holes, one magnetically arrested throughout and one initially weakly magnetized, each spanning more than 250~yr when scaled to the mass of M87*. We image the jet's magnetic energy density at M87's viewing angle and measure the PA as in the observations. In most 16~yr records, like the observed one, the PA varies by at least $10^\circ$ peak to peak. Periods close to 11~yr appear in these records about as often as in aperiodic noise with the same power spectrum. Neither simulation as a whole favors a periodic signal over red noise, while 3--13\% of the 16~yr records strongly favor a 6--16~yr periodic signal.
An apparent period in a 16~yr record therefore neither requires nor excludes precession; a longer observational record would test whether that period persists.
\end{abstract}

\section{Introduction} \label{sec:intro}

Relativistic jets launched from accreting supermassive black holes (BHs) are believed to draw their power from the spin of the BH, through large-scale magnetic fields that thread its event horizon \citep[e.g.,][]{BlandfordZnajek1977}.
Because jets follow, to first order, the rotation axis of the accretion flow \citep{Liska2018, Liska2023PhaseLag}, the direction of a jet is tied to the orientation and dynamics of the inner accretion flow.
Changes in this direction can thus serve as a probe of the inner accretion flow. Such changes are common: the inner jets of nearly all of the most frequently observed active galactic nuclei change direction on the sky by tens of degrees over one to two decades \citep{Lister2013, Lister2021}. Because these jets are viewed at small angles relative to their direction of propagation, small changes in their intrinsic direction are amplified in projection, with observed changes of tens of degrees corresponding to intrinsic changes of only $0.5$--$2^\circ$ \citep{Lister2013}. Constraining the dynamics of the inner accretion flow from such variations requires high angular resolution near the base of the jet and observations that are both frequent enough to sample the variability and long enough to span its timescale.

The jet of the nearby radio galaxy M87 satisfies these requirements. Owing to the proximity of M87 and to the large mass of its central BH (M87*), very long baseline interferometry (VLBI) resolves the base of this jet on scales of a few Schwarzschild radii \citep{Doeleman2012, Akiyama2015, Kim2018}, together with a ring-like accretion structure that connects it to the BH \citep{Lu2023}, and has monitored the jet for more than two decades \citep[e.g.,][]{Walker2018, Hada2024}.

These observations show that the direction of the jet is not constant. On the shortest timescales, the jet oscillates transversely with a period of about 1~yr \citep{Ro2023, Ro2026}, and every few years it alternates between a straight and a wiggling shape \citep{Britzen2017}. On longer timescales, the transverse position of the jet exhibits a quasi-periodicity of 8--10~yr \citep{Walker2018}, and its position angle (PA) at 0.7--3~mas from the radio core oscillates with a peak-to-peak amplitude of approximately $10^\circ$ and a period of 11~yr over 22~yr of observations \citep{Cui2023}. This oscillation has been interpreted as Lense--Thirring precession \citep{Lense1918, Cui2023}, in which frame dragging by the spinning BH causes a misaligned accretion disk \citep{Fragile2005, Fragile2007} and the jet launched along its axis \citep{Liska2018} to precess about the spin axis with a fixed period.

Interpreting the jet motion in M87* as sustained Lense--Thirring precession requires the inner accretion flow to remain misaligned with the black hole (BH) spin and dynamically tear off from the outer flow \citep{Nixon2012, NixonKing2012, Nealon2015, Nealon2016}. When the inner and outer flow remain coupled, simulations show that prograde disks with initial tilts of up to \(60^\circ\) around rapidly spinning BHs spread viscously and realign without sustained precession \citep{Liska2018, Liska2023PhaseLag, Chatterjee2025}. Disk tearing provides one possible route to sustained precession, although simulations suggest that it requires a radiatively cooled, geometrically thin disk \citep{Liska2021, Musoke2023QPO}. The accretion flow in M87* appears to be radiatively inefficient \citep{Prieto2016}, and horizon-scale polarimetry with the Event Horizon Telescope \citep[EHT;][]{EHT2019I} favors a magnetically arrested disk \citep[MAD;][]{EHT2021VIII}, in which magnetic flux accumulated near the BH is sufficient to disrupt steady inflow \citep{Narayan2003}. In this regime, tearing is expected to be suppressed, and magnetic torques tend to align the inner disk and jet base with the BH spin. The outer disk can remain misaligned without undergoing sustained precession \citep{McKinney2013}.

Even in accretion flows aligned with the BH spin, jets can change direction.
For example, in the MAD state, magnetic flux is expelled episodically from the BH through magnetic reconnection, in non-axisymmetric events known as flux eruptions \citep[e.g.,][]{Ripperda2022, ChatterjeeNarayan2022}. These eruptions have been reported to displace the base of the jet laterally in general relativistic magnetohydrodynamic (GRMHD) simulations, causing the jet to wobble \citep{Chatterjee2025}. In these simulations, the tilt of the jet from the BH spin axis at 10 gravitational radii ($r_{\rm g} \equiv GM/c^2$) fluctuates with a standard deviation of $2.1$--$4.4^\circ$, regardless of whether the disk was initially tilted \citep[by up to $60^\circ$;][Table~I]{Chatterjee2025}. In one of these simulations, the largest eruptions produce deviations in the tilt of nearly $10^\circ$, which recur at intervals of approximately 10~yr when scaled to the mass of M87*. Such a wobble has been proposed as an alternative origin of the quasi-periodic behavior of the M87 jet \citep{Walker2016, Chatterjee2025}.

Whether such a wobble can account for the observed PA variation has not been established, because the wobble and the variation have previously been quantified differently. In simulations, the wobble is measured as the three-dimensional tilt of the jet near the BH \citep[e.g.,][]{Chatterjee2025}. In the observations, the variation is measured as the PA of the jet on the sky at 0.7--3~mas from the radio core, in beam-convolved images averaged over 1~yr. These two quantities are not simply related, because the M87 jet is inclined by only about $17^\circ$ to the line of sight \citep{Biretta1999, Mertens2016}.
A comparison with the observations is further complicated by their duration, which covers fewer than two cycles of the inferred period. Over so few cycles, stochastic variability with a red-noise power spectrum can mimic a periodic signal \citep{Vaughan2016}, a caveat noted by \citet{Cui2023} and \citet{CuiLin2025}.

In this paper, we use two GRMHD simulations of accretion flows aligned with the BH spin, one magnetically arrested throughout and one that becomes arrested as its accretion rate declines, to test whether a wobble, rather than precession, can account for the observed PA variation. Each simulation spans more than 250~yr when scaled to the mass of M87*, more than ten times the duration of the observations. From these simulations, we construct synthetic images at the viewing angle of M87, measure the PA of the jet following the procedure applied to the VLBI data, and compare the observations with every 16~yr window of the resulting yearly PA series.
We show that the PA of a jet from an aligned flow commonly varies by as much as that of the M87 jet, but that its variation is better described by red noise than by a periodic signal. Section~\ref{sec:methods} describes the simulations and the PA measurement, Section~\ref{sec:results} presents the results, and Section~\ref{sec:discussion} discusses their implications.

\section{Methods} \label{sec:methods}

\subsection{GRMHD Simulations} \label{sec:sims}

We perform two three-dimensional GRMHD simulations with \textit{H-AMR}, a GPU-accelerated code that employs adaptive mesh refinement (AMR) and local adaptive time stepping \citep{Liska2018, Liska2022}. In the first simulation, the flow is magnetically arrested throughout (the MAD run). In the other, the flow begins in the weakly magnetized regime of ``standard and normal evolution'' \citep[SANE;][]{Narayan2012} and later becomes magnetically arrested (the initially SANE run). Both simulations solve the equations of ideal GRMHD, without radiative cooling, for an accretion flow whose angular momentum is aligned with the spin axis of a Kerr BH with dimensionless spin parameter $a = 0.9375$. The equations evolve the rest-mass density $\rho$, the internal energy density $u$, and the four-velocity $u^\mu$ of the gas, together with the fluid-frame magnetic-field four-vector $b^\mu$, expressed in Heaviside--Lorentz units. The gas and magnetic pressures are $p_{\rm gas} = (\Gamma - 1)\,u$, where $\Gamma$ is the adiabatic index, and $p_{\rm mag} = b^2/2$, where $b^2 = b^\mu b_\mu$.

\subsubsection{Grid and Refinement} \label{sec:grid}
The equations are solved in spherical Kerr--Schild coordinates, on a spherical grid with logarithmic spacing in radius and uniform spacing in $\theta$ and $\phi$. To prevent numerical artifacts at the coordinate singularity on the polar axis of the grid from affecting the jets, we tilt the BH spin axis, and with it the initial torus, by $90^\circ$ from the polar axis, so that both jets propagate in the equatorial plane of the grid. In radius, the grid extends from $0.9\,r_{\rm H} = 1.21\,r_{\rm g}$ to $10^6\,r_{\rm g}$, where $r_{\rm H} = r_{\rm g}[1 + (1 - a^2)^{1/2}] = 1.35\,r_{\rm g}$ is the radius of the event horizon. We adopt outflow boundary conditions at the radial boundaries, transmissive conditions at the polar boundaries, and periodic conditions at the azimuthal boundaries.

We adopt a base grid resolution of $N_r \times N_\theta \times N_\phi = 840 \times 192 \times 384$ in the $r$, $\theta$, and $\phi$-directions, respectively, divided into 480 blocks with a single-block resolution of $N_r^{\rm B} \times N_\theta^{\rm B} \times N_\phi^{\rm B} = 70 \times 32 \times 48$; within $30^\circ$ of the polar axis, the azimuthal resolution is reduced using static mesh refinement in the $\phi$-direction. We use up to four levels of AMR, each of which doubles the effective resolution in every direction. The third level, the highest reached in the initially SANE run, corresponds to $N_r \times N_\theta \times N_\phi = 6720 \times 1536 \times 3072$, and the fourth, reached only in the MAD run, to $N_r \times N_\theta \times N_\phi = 13{,}440 \times 3072 \times 6144$.
Over the interval we analyze (Section~\ref{sec:wobble}), the refined grid contains up to $1.1 \times 10^9$ cells in the MAD run and $8.1 \times 10^8$ cells in the initially SANE run.

The grid is refined according to the opening angle of the jets.
Beyond $25\,r_{\rm g}$, cells are identified as jet material if their magnetization, $\sigma \equiv b^2 / (\rho c^2)$, exceeds $2.5\,(r/r_{\rm g})^{-1/2}$ and if $u/\rho^\Gamma$ exceeds $10^{-2}$; this ratio increases monotonically with the specific entropy of the gas. At each radius, the solid angle $\Omega$ subtended by the material of each jet defines its half-opening angle, $\theta_{\rm j} \equiv (\Omega/\pi)^{1/2}$. Blocks containing jet material are refined until $\theta_{\rm j}$ spans at least one block in the polar direction. The transverse resolution of the jets is thereby maintained as they collimate.
Along the jets, the third level of refinement extends to $5000\,r_{\rm g}$ in most snapshots, five times farther than the $1000\,r_{\rm g}$ reached by an earlier GRMHD simulation of the M87 jet with AMR \citep{Davelaar2019}.

\begin{figure*}[p]
\plotone{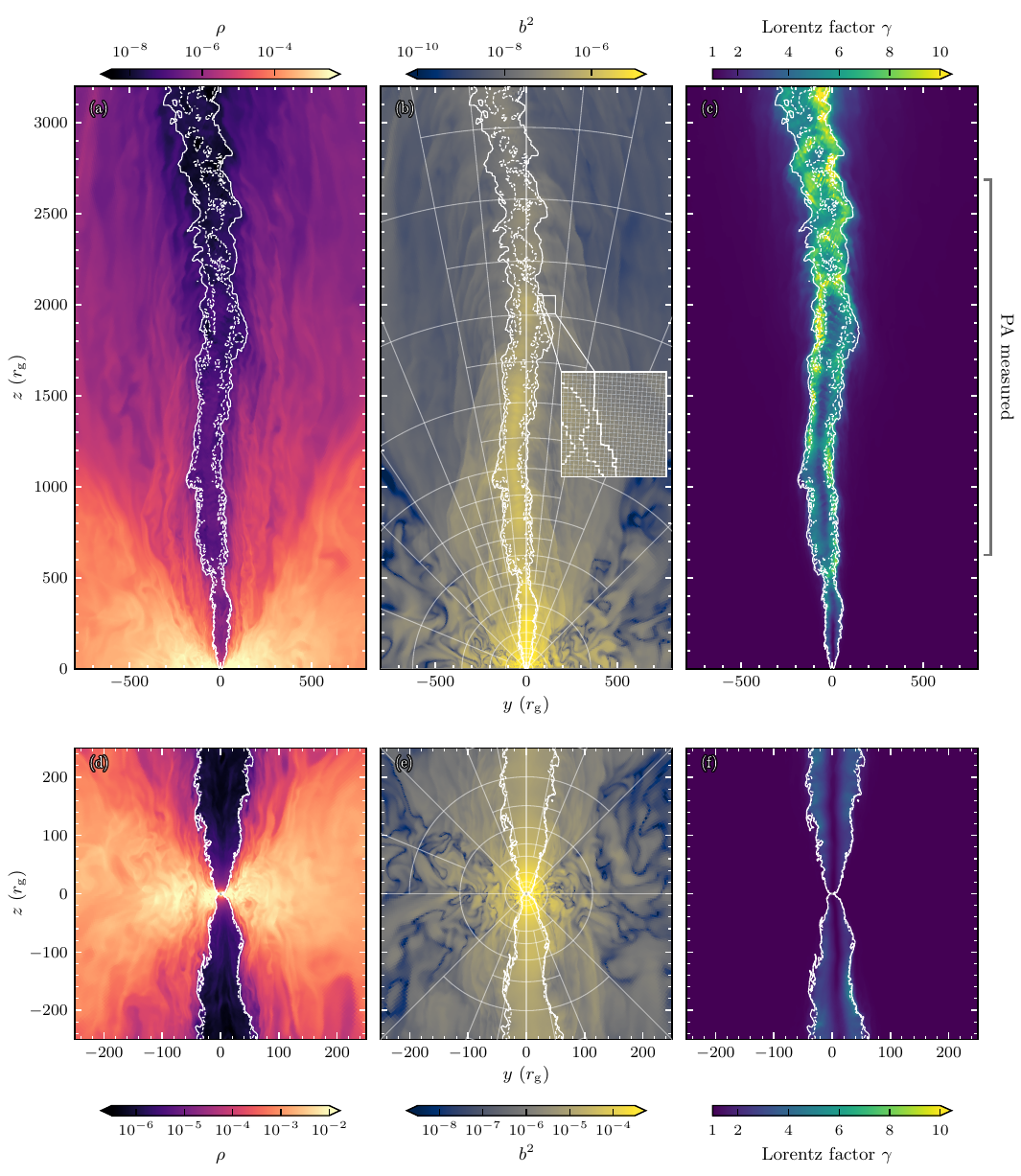}
\caption{Slices through the MAD run at $t = 2.275 \times 10^5\,r_{\rm g}/c$, in the plane that contains the spin axis ($z$) and the direction $y$ perpendicular to the line of sight, at the full resolution of the simulation. Columns show (a, d) the rest-mass density $\rho$, (b, e) $b^2$, and (c, f) the Lorentz factor $\gamma$. Panels (a)--(c) show the approaching jet out to $3200\,r_{\rm g}$ from the BH, and panels (d)--(f) both jets within $250\,r_{\rm g}$ of the BH. White contours mark $\sigma = 1$ (solid), the edge of the jet, and $\sigma = 3$ (dashed), the edge of the spine that we image (Section~\ref{sec:images}). Thin white lines in (b) and (e) outline the AMR blocks; the jet is at the third level of refinement beyond approximately $470\,r_{\rm g}$. The inset in (b) magnifies the $100\,r_{\rm g}$ square marked at the edge of the jet and shows the individual cells, approximately $4\,r_{\rm g}$ across. A bracket to the right of (c) marks 627--$2687\,r_{\rm g}$, the range of distances over which the PA is measured.
\label{fig:slices}}
\end{figure*}

Figure~\ref{fig:slices} shows the MAD run in slices through the full-resolution data of one snapshot. In both runs, the jets occupy evacuated, strongly magnetized funnels along the spin axis that are bounded by the denser accretion flow and its wind. The gas in these funnels accelerates as it flows outward.
The AMR blocks follow the jets: in this snapshot, the approaching jet is evolved at the third level of refinement beyond approximately $470\,r_{\rm g}$. At this level, cells span $0.12^\circ$, or 1.3--$5.4\,r_{\rm g}$ between 627 and $2687\,r_{\rm g}$, the distances over which we measure the PA. There, the $\sigma = 1$ surface typically lies 3.5--$7.0^\circ$ from the jet axis, so that 30--60 cells separate the axis from this surface. On the base grid alone, only four to seven cells would separate them. A jet resolved too coarsely cannot follow the small-scale structure that pinch instabilities create within the jet and therefore dissipates more of its energy, as found in axisymmetric simulations \citep{Chatterjee2019}.

\subsubsection{Initial Conditions} \label{sec:init}
On the base grid level, each simulation is initialized with a torus in hydrodynamic equilibrium \citep{Fishbone1976}.
The torus is threaded by a single loop of poloidal magnetic field, normalized to a plasma beta of $\max p_{\rm gas} / \max p_{\rm mag} = 100$. The internal energy of the torus is perturbed randomly by up to 2\% to seed the magnetorotational instability \citep{BalbusHawley1991}. The two simulations differ in the size of the torus, in the geometry of the loop, and in the adiabatic index $\Gamma$ of the gas. Apart from the BH spin, the initial conditions of the MAD run are those of the MAD simulation of \citet{ChatterjeeNarayan2022}. In the MAD run, the torus has its inner edge at $r_{\rm in} = 20\,r_{\rm g}$, its pressure maximum at $r_{\rm max} = 41\,r_{\rm g}$, and $\Gamma = 13/9$. Its loop is described by the vector potential $A_\phi \propto \max[(\rho/\rho_{\rm max})\,(r/r_{\rm in})^3 \sin^3\theta\,e^{-r/(400\,r_{\rm g})} - 0.2,\,0]$, where $\rho_{\rm max}$ is the maximum density of the torus and $(r, \theta, \phi)$ here denote spherical coordinates whose polar axis is the BH spin axis, not that of the grid. This loop supplies enough magnetic flux for the flow to become magnetically arrested within approximately $2 \times 10^3\,r_{\rm g}/c$. Apart from the value of $\Gamma$, the initial conditions of the initially SANE run are those of the benchmark problem used to compare GRMHD codes in the SANE regime \citep{Porth2019}. In the initially SANE run, the torus has its inner edge at $r_{\rm in} = 6\,r_{\rm g}$, its pressure maximum at $r_{\rm max} = 12\,r_{\rm g}$, and $\Gamma = 5/3$; its loop is described by $A_\phi \propto \max[\rho/\rho_{\rm max} - 0.2,\,0]$. The MAD and initially SANE runs are evolved for $2.59 \times 10^5\,r_{\rm g}/c$ and $2.51 \times 10^5\,r_{\rm g}/c$, respectively.

\subsubsection{Measured Quantities} \label{sec:quantities}
To follow the accretion state of each run, we measure three quantities every $25\,r_{\rm g}/c$ from reduced snapshots (Section~\ref{sec:images}), downsampled by a further factor of 8 in every direction: the mass accretion rate, the magnetic flux threading the BH, and the outflow efficiency. The mass accretion rate is the rest-mass flux toward the BH,
\begin{equation}
\dot{M}(r) = -\oiint \rho\,u^r \sqrt{-g}\,{\rm d}\theta\,{\rm d}\phi ,
\label{eq:mdot}
\end{equation}
where $g$ is the determinant of the metric. We measure this integral over the sphere at $r = 5\,r_{\rm g}$ rather than at the event horizon, because close to the BH, numerical floors on the density and internal energy, which keep $\sigma \leq 25$, $b^2/u \leq 750$, and $u/(\rho c^2) \leq 150$, inject gas into the strongly magnetized regions.

We normalize the magnetic flux and the energy outflow by $\langle \dot{M} \rangle$, the average of $\dot{M}(5\,r_{\rm g})$ over an interval of $3000\,r_{\rm g}/c$ centered on each snapshot.
With this average, the dimensionless magnetic flux threading the BH is
\begin{equation}
\phi_{\rm BH} = \frac{\sqrt{4\pi}}{2 \sqrt{\langle \dot{M} \rangle\,r_{\rm g}^2\,c}} \oiint |B^r| \sqrt{-g}\,{\rm d}\theta\,{\rm d}\phi ,
\label{eq:phibh}
\end{equation}
where $B^r$ is the radial component of the lab-frame magnetic field and the integral is taken over the event horizon, $r = r_{\rm H}$. The factor of $1/2$ gives the mean unsigned flux through one hemisphere of the horizon, and the factor of $\sqrt{4\pi}$ converts the magnetic field from the Heaviside--Lorentz units of the simulations to Gaussian (cgs) units.
In the magnetically arrested state, $\phi_{\rm BH}$ saturates at approximately 50 \citep{Tchekhovskoy2011} and fluctuates about this value as excess flux is expelled in flux eruptions.

The stress--energy tensor of the magnetized gas is $T^\mu_\nu = (\rho c^2 + u + p_{\rm gas} + b^2)\,u^\mu u_\nu + (p_{\rm gas} + p_{\rm mag})\,\delta^\mu_\nu - b^\mu b_\nu$. The energy flux toward the BH, as measured at infinity, is
\begin{equation}
\dot{E}(r) = \oiint T^r_t \sqrt{-g}\,{\rm d}\theta\,{\rm d}\phi .
\label{eq:edot}
\end{equation}
Following \citet{Tchekhovskoy2011}, we define the outflow efficiency as the net rate at which energy is returned to infinity relative to the average rate at which accretion supplies rest-mass energy, with both evaluated at $r = 5\,r_{\rm g}$,
\begin{equation}
\eta = \frac{\dot{M}c^2 - \dot{E}}{\langle \dot{M} \rangle c^2} .
\label{eq:eta}
\end{equation}
Because the simulations include no radiative cooling, this energy is carried outward entirely by the jets, the disk wind, and the disk.

To compare the simulated jets with the M87 jet, we also measure their width and speed across a series of full-resolution snapshots of each run, taken every $5625\,r_{\rm g}/c$ (5.7~yr) between $t = 2.5 \times 10^4$ and $2.5 \times 10^5\,r_{\rm g}/c$. At each distance $r$ from the BH, we take the axis of the approaching jet to be the mean direction of its strongly magnetized gas ($\sigma > 1$), weighted by $b^2$ and limited to within $60^\circ$ of the spin axis so as to exclude magnetized gas near the disk. We then measure the angle between the jet axis and the surface $\sigma = 1$ every $30^\circ$ in the azimuthal direction about the axis and take the median as the half-opening angle of the jet. The corresponding half-width of the jet, the distance from the axis to its edge, is $r$ times the sine of this angle. We characterize the speed of the gas by its bulk Lorentz factor relative to a normal (zero-angular-momentum) observer, $\gamma = \alpha\, u^t$, where $\alpha = (-g^{tt})^{-1/2}$ is the lapse function and $u^t$ is the time component of the four-velocity of the gas. At each distance, we report the median of each quantity over these snapshots.

\subsection{Analysis} \label{sec:analysis}

Our analysis follows the observational measurement of the PA of the M87 jet, made at projected distances of 0.7--3~mas from the radio core in 43~GHz VLBI images averaged over 1~yr and convolved with a 0.5~mas beam \citep{Cui2023}.
For comparison with M87, we convert times and lengths to physical and angular units by adopting the mass and distance of M87*, $M = 6.5 \times 10^9\,M_\odot$ and $D = 16.8$~Mpc \citep{EHT2019VI}, for which $1~{\rm yr} = 985.7\,r_{\rm g}/c$ and $1~{\rm mas} = 262\,r_{\rm g}$.

\subsubsection{Synthetic Images} \label{sec:images}

For each run, we compute synthetic images of the approaching jet for a fixed observer whose line of sight is inclined by $\theta_{\rm v} = 17^\circ$ to the BH spin axis, the viewing angle inferred for M87 \citep{Mertens2016}. The observations constrain the inclination of the line of sight to the spin axis but not its azimuth about that axis. We therefore analyze the images of a single observer, at an azimuth we define as $0^\circ$, and repeat the full analysis for azimuths of $45^\circ$ and $90^\circ$ in Appendix~\ref{app:azimuth}.
We adopt $b^2$ as a proxy for the synchrotron emissivity and restrict the emission to the strongly magnetized spine of the jet, where $\sigma > 3$, inside the $\sigma = 1$ surface that we take as the edge of the jet (Section~\ref{sec:limits}). The synchrotron power emitted per unit volume is proportional to $b^2$ at a fixed density and energy distribution of the radiating electrons \citep[e.g.,][for thermal electrons]{Mahadevan1996}. This density and distribution, however, depend on electron energization \citep[e.g.,][]{Chael2019} and plasma composition, which GRMHD does not model.

The image of the snapshot at time $t$ is given by
\begin{equation}
I(x, y, t) = \int_{ \ell \geq 0,\; \sigma > 3} b^2 \, {\rm d}\ell ,
\label{eq:image}
\end{equation}
where $x$ and $y$ are coordinates in the plane of the sky through the BH, with $x$ along the projected spin axis, increasing toward the approaching jet, and $y$ perpendicular to it. The integration variable $\ell$ is the distance along the line of sight from this plane toward the observer. Because the integral covers only the near side of this plane, each image contains only the approaching jet.

We correct the images for the light-travel delay along the jet.
A point on the spin axis at a projected distance $x$ from the BH is closer to the observer than the BH by $x \cot\theta_{\rm v}$, so its radiation arrives together with that emitted at $x = 0$ at time $t$ only if it is emitted at
\begin{equation}
t_{\rm e}(x) = t + \frac{x \cot\theta_{\rm v}}{c} = t + 3.27\,\frac{x}{c} .
\label{eq:delay}
\end{equation}
Across the 0.7--3~mas over which the PA is measured, $t_{\rm e}$ increases by $1970\,r_{\rm g}/c$ (2.0~yr), twice the 1~yr over which the observed images are averaged. We therefore construct delay-corrected images,
\begin{equation}
\tilde{I}(x, y, t) = I\left[x, y, t_n(x)\right] ,
\label{eq:delayimage}
\end{equation}
where $t_n(x)$ is the time of the snapshot closest to $t_{\rm e}(x)$.
We neglect gravitational lensing and redshift, which are negligible at the distances where the PA is measured. We also neglect Doppler boosting and relativistic aberration, whose effect on the PA we discuss in Section~\ref{sec:limits}.

To obtain a second realization of each run, we also image the counter-jet for a second observer, who views it approaching from the same angle $\theta_{\rm v}$. For this observer, we construct delay-corrected images and measure the PA of the counter-jet using the same method (Section~\ref{sec:pa}).

The simulations produce two kinds of snapshots. Full snapshots, written every $100\,r_{\rm g}/c$, contain the data at the full resolution of the grid. Reduced snapshots, written every $25\,r_{\rm g}/c$ (9.3~d for M87*), store the data at half the resolution in every direction ($3360 \times 768 \times 1536$ for the third refinement level).
We therefore derive all time-dependent quantities from the 10,336 reduced snapshots of the MAD run and the 10,019 of the initially SANE run, and use full snapshots only for Figure~\ref{fig:slices}, for the jet profiles (Section~\ref{sec:results}), and for the volume renderings in Section~\ref{sec:jet3d} and Appendix~\ref{app:jet3d}. The spacing of the reduced snapshots sets the shortest period we can follow, which corresponds to a Nyquist frequency of 19.7~yr$^{-1}$. We compute the synthetic images of both jets from the 9501 reduced snapshots of each run that lie between $t = 1.25 \times 10^4$ and $2.5 \times 10^5\,r_{\rm g}/c$. To reduce the cost of interpolating these snapshots along each line of sight, we first downsample them by a further factor of 4 in $r$ and 8 in $\theta$ and $\phi$.
In a 16~yr window of each run, data sampled twice as finely change the yearly PAs by less than $0.1^\circ$ rms (Appendix~\ref{app:pa}).

\subsubsection{Jet Position Angle} \label{sec:pa}

\begin{figure}[t!]
\plotone{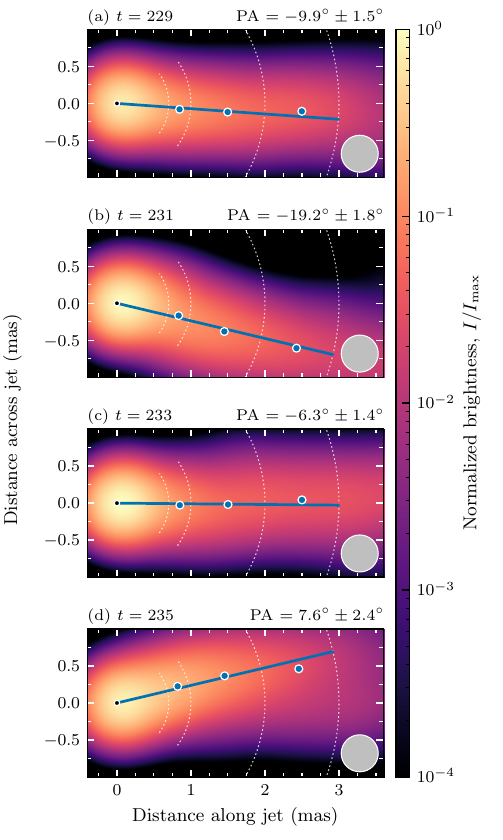}
\caption{Yearly images of the approaching jet in the MAD run at (a) $t = 229 \times 10^3\,r_{\rm g}/c$, (b) $231 \times 10^3\,r_{\rm g}/c$, (c) $233 \times 10^3\,r_{\rm g}/c$, and (d) $235 \times 10^3\,r_{\rm g}/c$, viewed at $\theta_{\rm v} = 17^\circ$. Each panel is the average over 1~yr of the delay-corrected images (Section~\ref{sec:images}), which show $b^2$ integrated along the line of sight through the jet spine ($\sigma > 3$), convolved with a 0.5~mas beam (gray disk) and normalized to the brightest pixel of the four panels. As in \citet{Cui2023}, the jet points to the right: the images are rotated counterclockwise by $5.8^\circ$, so that the mean PA of the 16~yr window at $t = (219$--$235) \times 10^3\,r_{\rm g}/c$ ($-5.8^\circ$) is horizontal and the projected spin axis (PA $= 0$) lies $5.8^\circ$ above it. Dotted arcs mark the boundaries of the three subregions, at 0.7, 1, 2, and 3~mas from the BH (black dot). Blue dots, placed at the mid-radius of each subregion, mark the PA of that subregion, the center of its angular brightness profile. The blue line marks the mean of the three subregion PAs, which is given above each panel together with their standard deviation, $\sigma_{\rm sub}$. These epochs are circled in Figure~\ref{fig:pa_timeseries}a.
\label{fig:snapshots}}
\end{figure}

We define the PA of the jet as its angle in the image plane, measured counterclockwise from the projected spin axis of the BH (Figure~\ref{fig:snapshots}). Because the simulated images have no intrinsic orientation on the sky, this zero point is a convention; our results depend only on the variations of the PA.
We first average the delay-corrected images over consecutive intervals of 1~yr and convolve each average with a circular 0.5~mas ($131\,r_{\rm g}$) Gaussian beam. In each yearly image, we then define three annular subregions at projected distances of 0.7--1, 1--2, and 2--3~mas from the BH (Figure~\ref{fig:snapshots}), which together span deprojected distances of 627--$2687\,r_{\rm g}$ along the jet.\footnote{The subregions, and the mean and standard deviation of their PAs, are those of the observational analysis, as specified by its authors in a comment of 2024 July 18 on the online version of \citet{Cui2023}, \url{https://www.nature.com/articles/s41586-023-06479-6}.} Within each subregion, the brightness is integrated over radius, and a Gaussian with a constant offset is fitted to the resulting angular brightness profile; its center defines the PA of the subregion. This definition differs from the observational one: because the M87 jet is limb brightened \citep{Walker2018}, the midpoint between its two limbs was used in the observational analysis, whereas our images contain a single
ridge.
As in the observational analysis, we take the PA of each simulated year as the mean of the PAs of the three subregions, and their standard deviation, $\sigma_{\rm sub}$, as the uncertainty of the PA (Appendix~\ref{app:pa}).
Over the interval analyzed (Table~\ref{tab:runs}), each run provides a series of 237 yearly PAs.

\subsubsection{Comparison with the Observed Record} \label{sec:timeseries}

We compare the simulated PA series with the variation of the M87 jet reported by \citet{Cui2023}. Their VLBI measurements from 2000--2022 indicate an oscillation of the PA about $288^\circ$ with a peak-to-peak amplitude of approximately $10^\circ$, and a periodic fit to the yearly PAs of 2006--2022 at 22 and 43~GHz, which we refer to as the observed record, gives a period of $11.24 \pm 0.47$~yr ($11.01 \pm 0.61$~yr from the 43~GHz PAs alone).
To match the 16~yr span of the observed record, we extract from each simulated series every window of 17 consecutive yearly PAs. Each run provides 221 such windows, of which 13 do not overlap. For each window, we compute the rms and the peak-to-peak variation of the PA.

To characterize how the variations depend on timescale, we also fit the power spectral density (PSD) of each full series with a power law, $P(f) \propto f^{-\alpha}$, following \citet{Vaughan2010}; Appendix~\ref{app:psd} gives the details.

We then apply two tests to each window. Test~1 asks whether the window has a dominant period comparable to the observed one. We compute the generalized Lomb--Scargle periodogram of the window \citep{Zechmeister2009, VanderPlas2018}, weighting each PA by the inverse square of its uncertainty, at periods from 2.2~yr to three times the span of the window, and define the period of the window as that of the highest peak. We then count the windows whose period lies in a broad range around the observed period, 6--20~yr, and in a narrow range within approximately 25\% of it, 8.4--14~yr. With only 17 points, the period of a window can fall in these ranges even if the window contains no periodic signal. To estimate how often such chance periods occur, we apply the same test to synthetic records of 17 yearly points with equal uncertainties and no periodic component, drawn from noise that follows the PSD fitted to the full series of each run.

Test~2 asks whether a periodic signal describes a given window better than red noise alone. By red noise, we mean stochastic variability whose power increases toward longer periods. We model this variability as a Gaussian process with an exponential covariance function \citep[e.g.,][]{Aigrain2023}, together with a white-noise term that accounts for scatter in excess of the PA uncertainties (Equation~(\ref{eq:covariance})). We compare this red-noise model with a periodic model, which adds to the red noise a sinusoid with a period between 2.2~yr (the shortest period of Test~1) and 60~yr. We also apply Test~2 to the full series of each run and extend the longest period to 120~yr for these series. We find the best-fitting parameters of both models by maximizing their likelihood and compare the models using the Bayesian information criterion \citep[BIC;][]{Schwarz1978}. For a model with $n_{\rm p}$ free parameters fitted to $N$ yearly PAs, the BIC is
\begin{equation}
{\rm BIC} = n_{\rm p} \ln N - 2 \ln L_{\max} ,
\label{eq:bic}
\end{equation}
where $L_{\max}$ is the likelihood of the PAs under the best-fitting parameters of the model. The model with the lower BIC is preferred. We define $\Delta{\rm BIC} \equiv {\rm BIC}_{\rm per} - {\rm BIC}_{\rm rn}$, where the subscripts denote the periodic model and red noise alone, so that negative values favor the periodic model. By convention, a difference in BIC larger than 5 is regarded as strong evidence for the model with the lower BIC \citep{Liddle2007}. Thus $\Delta{\rm BIC} < -5$ is strong evidence for the periodic model, and $\Delta{\rm BIC} > +5$ strong evidence for red noise alone. To estimate how often aperiodic noise reaches these thresholds, we apply Test~2 to 300 synthetic records of each kind used to calibrate Test~1. We scale the records of each run so that their median rms equals that of the windows of this run, and assign to each record the PA uncertainties of a randomly chosen window.
A window passes both tests if its periodogram period and the period of its fitted sinusoid both lie between 8.4 and 14~yr and the periodic model is strongly preferred.

\begin{figure*}[ht!]
\plotone{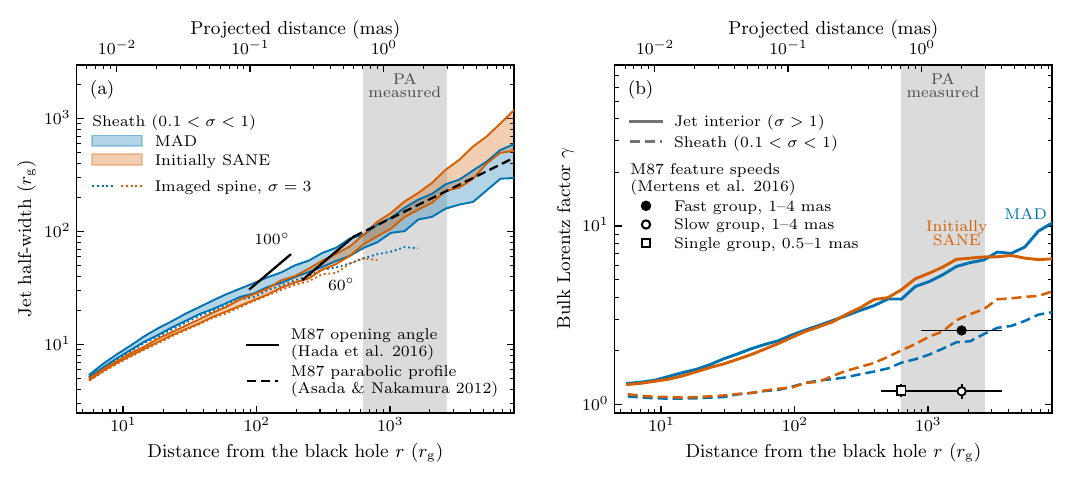}
\caption{(a) Half-width and (b) bulk Lorentz factor of the approaching jet vs.\ distance $r$ from the BH, in the MAD (blue) and initially SANE (orange) runs and in the M87 jet (black). Simulated profiles are medians over 41 full snapshots. M87 distances are deprojected for $\theta_{\rm v} = 17^\circ$. Gray bands mark where the PA is measured (0.7--3~mas). (a)~Colored bands span the sheath, from the edge of the jet at $\sigma = 1$ to $\sigma = 0.1$; dotted curves mark $\sigma = 3$, the edge of the imaged spine. Each curve ends where the gas above its $\sigma$ threshold breaks into patches, that is, where the curve departs by more than 15\% from the half-width of a cone covering the same area of the sphere as this gas. Beyond $4200\,r_{\rm g}$, where this happens to the $\sigma > 1$ gas of the initially SANE run, we instead plot the half-widths of such cones for this run's gas above $\sigma = 1$ and $0.1$. Solid black lines show the half-widths implied by the apparent full opening angles of the M87 jet, approximately $100^\circ$ and $60^\circ$ \citep{Hada2016}, and the dashed line the parabolic profile, a half-width $\propto r^{0.58}$ \citep{Asada2012}, drawn from the end of the $60^\circ$ cone. (b)~Area-weighted median of $\gamma$ where $\sigma > 1$ (solid) and in the sheath, $0.1 < \sigma < 1$ (dashed). Symbols show $\gamma$ of the fast and slow groups of moving features at 1--4~mas (filled and open circles) and of the single group at 0.5--1~mas (open square), converted from their apparent speeds \citep{Mertens2016}; bars span their ranges.
\label{fig:profiles}}
\end{figure*}

\subsubsection{Response to Flux Eruptions} \label{sec:eruptions}

To test whether the PA responds to individual flux eruptions, we identify eruptions as maxima of the $\phi_{\rm BH}$ series, smoothed over $125\,r_{\rm g}/c$, that are separated by at least $2000\,r_{\rm g}/c$ and precede a decline of at least 10\% within $1500\,r_{\rm g}/c$. We consider only eruptions after the yearly average of $\phi_{\rm BH}$ first reaches 50 and whose response can be followed from $3000\,r_{\rm g}/c$ before to $6000\,r_{\rm g}/c$ after the maximum. For this test, we measure the PA in each beam-convolved, delay-corrected image individually, rather than in yearly averages, so that sampling is performed every $25\,r_{\rm g}/c$. We take the median PA over the $1000\,r_{\rm g}/c$ before the maximum as the pre-eruption PA. We define the response of the PA to an eruption as the absolute difference between the PA and the pre-eruption PA, averaged over the $1000\,r_{\rm g}/c$ after the maximum. This interval is long enough for any disturbance faster than $0.75\,c$ to propagate from the base of the jet to all three subregions. We find that changes of the PA move outward at 0.82--$0.84\,c$.

\begin{deluxetable}{lccc}
\tablecaption{Jet Position-Angle Statistics of the Simulations and of M87
\label{tab:runs}}
\tablehead{\colhead{} & \colhead{MAD} & \colhead{Initially SANE} & \colhead{M87 (observed)\tablenotemark{c}}}
\startdata
\sidehead{Full record}
Analyzed interval ($10^3\,r_{\rm g}/c$) & 13.3--246.9 & 13.3--246.9 & 2006--2022 \\
PA rms (deg) & 6.3 & 8.5 & \nodata \\
\sidehead{16~yr windows}
PA rms (deg)\tablenotemark{a} & 5.3 (3.7--6.4) & 4.0 (2.7--8.4) & \nodata \\
PA peak-to-peak (deg)\tablenotemark{a} & 19.3 & 13.4 & $\approx 10$ \\
Windows with peak-to-peak $\geq 10^\circ$ & 216 of 221 (98\%) & 183 of 221 (83\%) & \nodata \\
Windows with period 6--20 yr\tablenotemark{b} & 91 of 221 (41\%) & 118 of 221 (53\%) & $11.24 \pm 0.47$ yr \\
Windows with period 8.4--14 yr\tablenotemark{b} & 31 of 221 (14\%) & 35 of 221 (16\%) & \nodata \\
\enddata
\tablecomments{Yearly PAs of the approaching jet. Windows span 16~yr (17 yearly PAs).}
\tablenotetext{a}{Median over the 221 windows; 16th--84th percentiles in parentheses.}
\tablenotetext{b}{For the simulations, the period of the highest periodogram peak (Test~1).}
\tablenotetext{c}{Reported by \citet{Cui2023}; the amplitude is from their single epochs of 2000--2022.}
\end{deluxetable}

We also compute the response over a second interval, from 350 to $1350\,r_{\rm g}/c$ after the maximum, to capture changes that start only when the tilt of the jet base in the MAD run responds most strongly, 300--$400\,r_{\rm g}/c$ after the maximum (Appendix~\ref{app:jet3d}). 
The PA varies on timescales of $1000\,r_{\rm g}/c$ even without eruptions. We therefore compare the mean response to the eruptions with the mean response after the same number of randomly chosen times, repeated for 1000 random draws. We conclude that the PA responds to eruptions in an interval only if the mean response to the eruptions exceeds 95\% of these values.

\subsubsection{Direction of the Jet in Three Dimensions} \label{sec:jet3dmethod}

To trace the variations of the PA to their origin, we also measure the direction of the jet in three dimensions. In each radial shell, we define the jet axis as the $b^2$-weighted mean direction of the gas with $\sigma > 1$ on the approaching side of the BH. The jet axis thus describes the jet as a whole, bounded by the $\sigma = 1$ surface, rather than only the spine with $\sigma > 3$ that the synthetic images show.
Only the component of the jet axis perpendicular to the plane that contains the spin axis and the line of sight changes the PA.
We define the tilt of the jet, $\mathcal{T}$, as the angle between the jet axis and the spin axis of the BH, and the direction of the tilt, $\mathcal{P}$, as the azimuth of the jet axis about the spin axis. We measure the axis every $25\,r_{\rm g}/c$ in four shells at the base of the jet, at 5--10, 10--20, 20--35, and 35--$50\,r_{\rm g}$, and every $100\,r_{\rm g}/c$ in seven shells between 100 and $2600\,r_{\rm g}$, which cover the region where the PA is measured. To relate the jet to the disk, we also measure the rotation axis of the disk in three shells, at 5--10, 10--20, and 20--$45\,r_{\rm g}$. In each shell, we define the rotation axis as the direction of the angular momentum of the gas with $\sigma < 1$,
\begin{equation}
\mathbf{L} = \int_{\sigma < 1} \rho\, u^t\, (\mathbf{x} \times \mathbf{v})\, r^2 \sin\theta\, {\rm d}r\, {\rm d}\theta\, {\rm d}\phi ,
\label{eq:diskL}
\end{equation}
where $\mathbf{x}$ is the Cartesian position and $\mathbf{v}$ the coordinate velocity of the gas, with components $v^i = u^i/u^t$.

Precession and an irregular wobble differ in how the direction of the tilt evolves. Under precession, $\mathcal{P}$ advances at a fixed rate, whereas in an irregular wobble its advance varies in time. We quantify this difference by the coherence of the direction over an interval $\Delta t$,
\begin{equation}
\kappa(\Delta t) = \frac{|\langle w\, e^{i\Delta\mathcal{P}} \rangle|}{\langle w \rangle} ,
\label{eq:coherence}
\end{equation}
where $\Delta\mathcal{P} = \mathcal{P}(t + \Delta t) - \mathcal{P}(t)$ is the advance of the direction over $\Delta t$, the averages run over $t$, and the weight $w = \sin\mathcal{T}(t + \Delta t)\, \sin\mathcal{T}(t)$ reduces the contribution of times at which the jet is nearly aligned with the spin axis and its direction is poorly defined. The coherence equals 1 when the direction advances by the same angle over every interval $\Delta t$, as under precession, and decreases toward 0 as the advance varies. To test whether the tilt of the jet far from the BH follows that of its base or of the disk, we correlate the two tilts, treating each as a two-dimensional vector perpendicular to the spin axis; the correlation is 1 when the two tilts move in step and 0 when they move independently (Appendix~\ref{app:jet3d}).

\section{Results} \label{sec:results}

Figure~\ref{fig:profiles} compares the structure of the simulated jets with that of the M87 jet in the region where its PA is measured (Section~\ref{sec:quantities}).
Between 60 and $2600\,r_{\rm g}$, the half-width of the jet increases as $r^{0.51}$ in the MAD run and as $r^{0.65}$ in the initially SANE run (Figure~\ref{fig:profiles}a). These two power laws bracket that of the M87 jet, whose width increases as $r^{k}$ with $k = 0.56$--0.60, where $r$ is the deprojected distance from the core \citep{Asada2012} or from the BH \citep{Hada2013}.
We scale this power law to the width at a single distance, 0.6~mas, the outer end of the region in which the apparent opening angle of the jet is approximately $60^\circ$ \citep{Hada2016}.
With this scaling, where the PA is measured, the half-width of the simulated jets at $\sigma = 1$ is 0.7--1.0 times half the separation of the two limbs of the M87 jet, from which its opening angle is measured.

\begin{figure*}[ht!]
\plotone{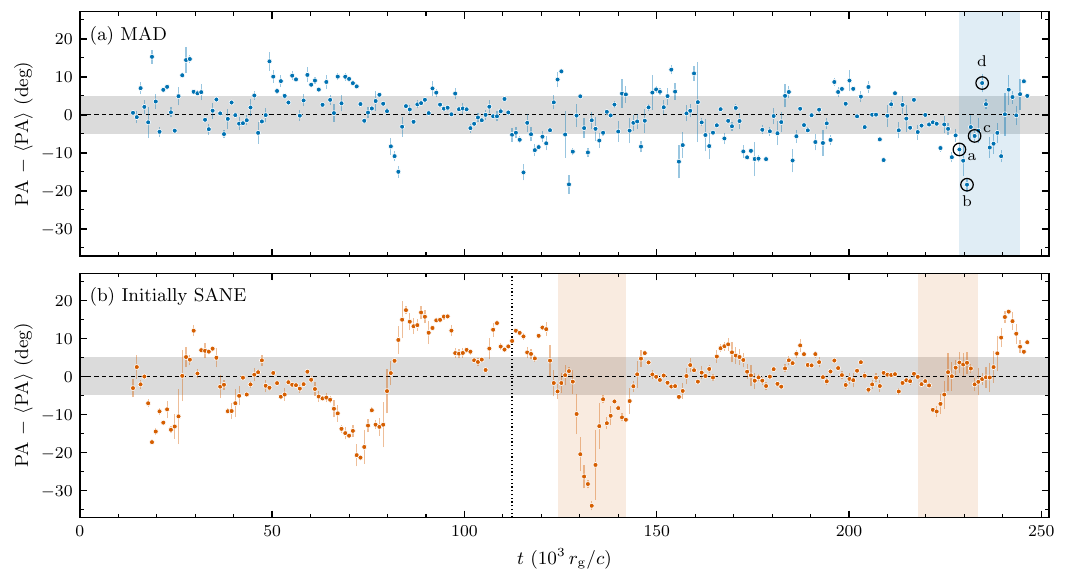}
\caption{Yearly PA of the approaching jet in (a) the MAD run and (b) the initially SANE run, relative to the time average of each run ($-0.8^\circ$ and $+1.3^\circ$; dashed lines). Each point is the mean PA of the three subregions in one yearly image, and error bars show their standard deviation, $\sigma_{\rm sub}$. Error bars smaller than the symbols are hidden behind them. The gray band, $10^\circ$ wide, indicates the approximate peak-to-peak amplitude reported for the M87 jet \citep{Cui2023}. Blue and orange shading marks the 16~yr windows that pass both tests (periodogram and fitted periods of 8.4--14~yr and the periodic model strongly preferred, $\Delta{\rm BIC} < -5$; Section~\ref{sec:periodic}); overlapping windows are shaded as one stretch. Circled points a--d mark the epochs of Figure~\ref{fig:snapshots}. The dotted line in (b) marks the time at which the yearly average of $\phi_{\rm BH}$ first reaches 50.
\label{fig:pa_timeseries}}
\end{figure*}

As they collimate, the jets also accelerate.
In both runs, $\gamma$ increases with radius out to about $2600\,r_{\rm g}$, beyond which it keeps rising in the MAD run but levels off at 6.5--6.8 in the initially SANE run (Figure~\ref{fig:profiles}b). Where the PA is measured, the area-weighted median of $\gamma$ is 3.9--6.7 within the $\sigma = 1$ surface. In the sheath, which we take to be the more weakly magnetized gas with $0.1 < \sigma < 1$ around the jet, $\gamma$ rises from 1.7 at 0.7~mas to 2.5 at 3~mas in the MAD run and from 2.0 to 3.4 in the initially SANE run. The Lorentz factors inferred for the moving features of the M87 jet rise from 1.1--1.3 at 0.5--1~mas to 2.5--2.7 for its fast features at 1--4~mas, whereas those of its slow features at 1--4~mas are 1.1--1.3 \citep{Mertens2016, Walker2018}.
Where the PA is measured, the shape of the simulated jets and their width at $\sigma = 1$ are therefore consistent with those of the M87 jet, and the Lorentz factors of their sheaths are consistent with those of its fastest features; the spine that the images show is narrower than the M87 jet (Figure~\ref{fig:profiles}a).

\subsection{Apparent Jet Wobble} \label{sec:wobble}

\begin{figure*}[ht!]
\plotone{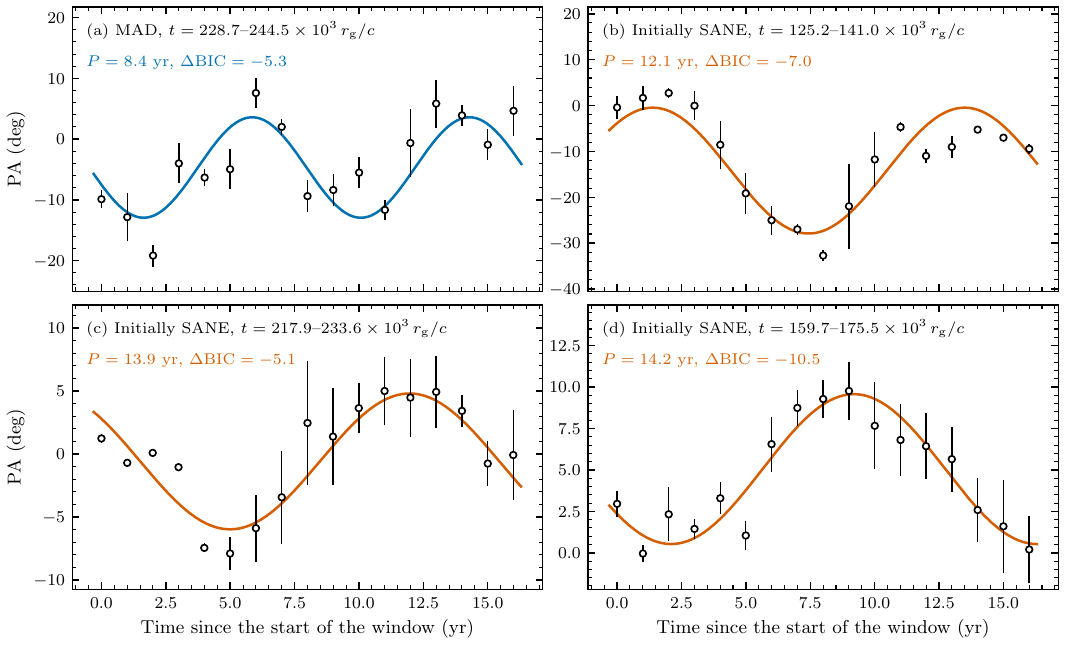}
\caption{Sinusoids fitted to four 16~yr windows of the yearly PA. Panels (a)--(c) show the window of the MAD run and two of the four windows of the initially SANE run that pass both tests (Section~\ref{sec:periodic}), panel (b) during the largest excursion of the PA in that run (Section~\ref{sec:state}). Panel (d) shows a window of the initially SANE run that swings by $9.8^\circ$, close to the reported amplitude, and strongly favors the periodic model, but whose periodogram period, 14.4~yr, lies just outside the narrow range of Test~1 (8.4--14~yr). Points show the yearly PA relative to the projected spin axis, with error bars $\sigma_{\rm sub}$. Curves show the sinusoid of the best-fitting periodic model of Test~2, whose period $P$ and $\Delta{\rm BIC}$ are given in each panel. Error bars smaller than the symbols are hidden behind them.
\label{fig:period_fits}}
\end{figure*}

Despite the alignment of both accretion flows with the BH spin, the PA of the approaching jet varies continually. Figure~\ref{fig:snapshots} shows four yearly images of the MAD run, in which the PA of the jet decreases from $-9.9^\circ \pm 1.5^\circ$ to $-19.2^\circ \pm 1.8^\circ$ within 2~yr and rises to $+7.6^\circ \pm 2.4^\circ$ over the following 4~yr. Figure~\ref{fig:pa_timeseries} shows that such changes persist throughout both runs. Over the 237~yr analyzed, from $t = 1.33 \times 10^4$ to $2.47 \times 10^5\,r_{\rm g}/c$, the yearly PAs have an rms about their mean of $6.3^\circ$ in the MAD run and $8.5^\circ$ in the initially SANE run (Table~\ref{tab:runs}). These variations far exceed the uncertainties of the yearly PAs (Appendix~\ref{app:pa}).

To compare the variations of the simulated PA with those of the M87 jet, we evaluate them over the 221 windows of each run, which have the length of the observed record. The PA of the M87 jet varies with a peak-to-peak amplitude of approximately $10^\circ$ \citep{Cui2023}.
In both runs, the median peak-to-peak variation of a window exceeds this amplitude, and most windows swing by at least $10^\circ$ (Table~\ref{tab:runs}). Because the peak-to-peak variation of a window is set by its two most extreme PAs, we also compare the rms. A sinusoid with the observed peak-to-peak amplitude of $10^\circ$ has an rms of $3.5^\circ$.
The median rms of the windows, $5.3^\circ$ in the MAD run and $4.0^\circ$ in the initially SANE run, exceeds this value (Table~\ref{tab:runs}). When measured following the observational procedure, the PA of a jet from an accretion flow aligned with the BH spin thus varies by at least as much as that of the M87 jet in most windows of both runs; in the MAD run, the median peak-to-peak variation is nearly twice the observed amplitude.

The two runs differ, however, in the timescales of their variations. In the MAD run, the PA changes considerably from one year to the next: consecutive yearly PAs differ by $6.0^\circ$ rms. Its PSD is correspondingly shallow, with a slope of $\alpha = 0.62$. In the initially SANE run, the PA varies more gradually: consecutive yearly PAs differ by $3.5^\circ$ rms. Its PSD is steep, with $\alpha = 2.52$ at periods shorter than 31~yr (Appendix~\ref{app:psd}). Because a steep PSD concentrates the variability at long periods, the initially SANE run varies less than the MAD run on timescales up to 16~yr but more over the full 237~yr (Table~\ref{tab:runs}). The two runs thus produce variations comparable in amplitude to the observed one, but with markedly different power spectra.

\subsection{Is the Wobble Periodic?} \label{sec:periodic}

We next examine whether these variations exhibit a dominant period comparable to the reported one. Figure~\ref{fig:pa_timeseries} shows no evidence for a period that persists over the full 237~yr: Test~2 prefers red noise alone to the periodic model in both runs, with $\Delta{\rm BIC} = +3.3$ in the MAD run and $+5.1$ in the initially SANE run (Appendix~\ref{app:models}).

Within windows of 16~yr, by contrast, apparent periods are common, but they occur about as often as in aperiodic noise. In the MAD run, 41\% of the windows have a period between 6 and 20~yr, and 14\% a period between 8.4 and 14~yr, within about 25\% of the reported period; in the initially SANE run, these fractions are 53\% and 16\%, respectively (Table~\ref{tab:runs}). The synthetic records of Section~\ref{sec:timeseries}, which follow the PSD fitted to each run but contain no period, give similar fractions: 39--54\% between 6 and 20~yr and 16--22\% between 8.4 and 14~yr. Test~2 gives the same result: a strongly preferred period ($\Delta{\rm BIC} < -5$) between 6~yr and the 16~yr span of a window occurs in 3\% of the windows of the MAD run and 13\% of those of the initially SANE run, against 6\% and 11--17\% of the synthetic records. In records of 17 yearly points, an apparent period, even one strongly preferred over red noise, is therefore not by itself evidence of a periodic process.

\begin{figure*}[tp]
\plotone{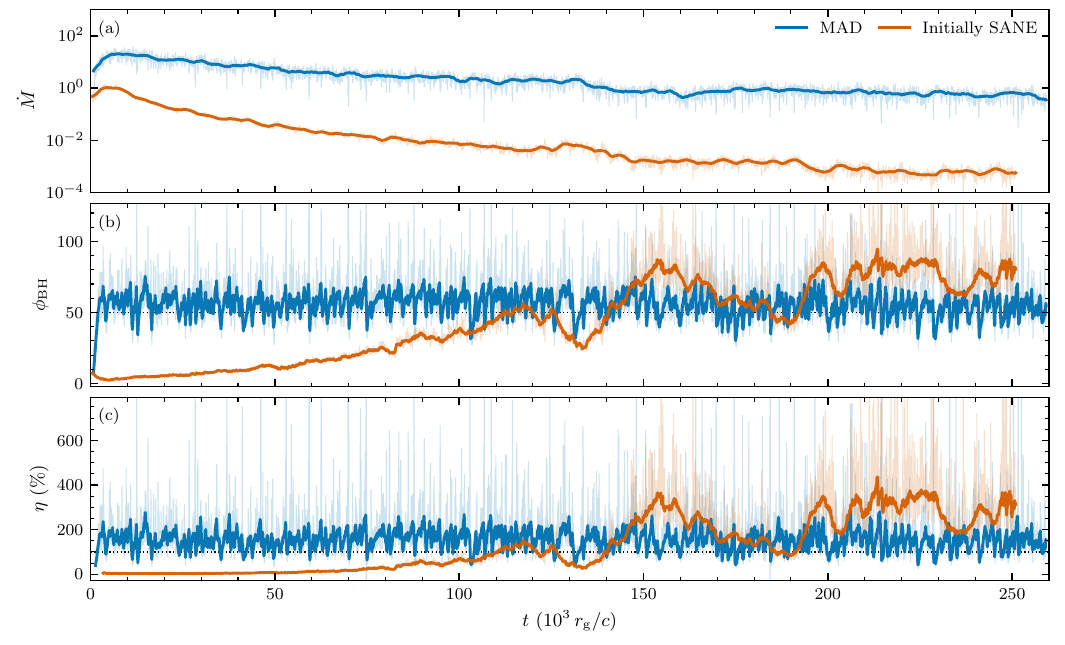}
\caption{(a) Accretion rate $\dot{M}$ at $5\,r_{\rm g}$, (b) normalized magnetic flux threading the event horizon, $\phi_{\rm BH}$, and (c) outflow efficiency $\eta$ as functions of time in the MAD (blue) and initially SANE (orange) runs. In (a), thick curves show $\langle \dot{M} \rangle$, the running average of $\dot{M}$ over $3000\,r_{\rm g}/c$, and thin, faint curves $\dot{M}$ itself; in (b) and (c), thick and thin curves are normalized by $\langle \dot{M} \rangle$ and by $\dot{M}$, respectively. Dotted lines mark $\phi_{\rm BH} = 50$, about which $\phi_{\rm BH}$ saturates in the magnetically arrested state, and $\eta = 100\%$. The MAD run remains magnetically arrested throughout the interval analyzed, whereas in the initially SANE run, $\phi_{\rm BH}$ rises as the accretion rate declines.
\label{fig:horizon}}
\end{figure*}

Figure~\ref{fig:period_fits} demonstrates that a window can match the reported period or the reported amplitude. For the observer at $0^\circ$ azimuth, however, none matches the reported period and amplitude together with the close fit of the observed record.
Only one of the 221 windows of the MAD run and four of those of the initially SANE run pass both tests (Figures~\ref{fig:pa_timeseries} and \ref{fig:period_fits}a--c). These windows swing by 13--$35^\circ$, more than the reported amplitude, and three of them owe their period to a single event, the largest excursion of the PA in the initially SANE run (Section~\ref{sec:state}). Windows that swing by about the reported amplitude, 8--$12^\circ$, can also strongly favor the periodic model, but none of them has a fitted period between 8.4 and 14~yr (Figure~\ref{fig:period_fits}d). The observed record, moreover, follows its periodic fit closely: the fit has a reduced $\chi^2$ of 1.25 \citep{Cui2023}, so that the yearly PAs depart from the fitted curve by about their uncertainties. When each simulated window is fitted with the sinusoid at the highest peak of its Test~1 periodogram, with the same weights, no window of the MAD run has a reduced $\chi^2$ of 2 or less at the azimuth of the main text, and none of the initially SANE run combines such a fit with the reported swing and period.

\subsection{Wobble and Accretion State} \label{sec:state}

The two runs differ markedly in their accretion state (Figure~\ref{fig:horizon}), which allows us to test whether the magnetic flux on the BH affects the PA variations and whether these variations follow individual flux eruptions. The MAD run remains magnetically arrested throughout the interval analyzed: $\phi_{\rm BH}$ fluctuates about a median of 57, its yearly average falls below 50 for at most two consecutive years, and the median outflow efficiency is 156\%. In the initially SANE run, by contrast, the accretion rate declines by a factor of 500, whereas the magnetic flux on the event horizon stays within a factor of about two, so that $\phi_{\rm BH}$ rises from 5 to 77, exceeding the values of the MAD run. This value lies between the saturation values of approximately 50--60 found in simulations of MADs around rapidly spinning BHs \citep{Tchekhovskoy2011, Narayan2022} and of approximately 85--95 found in similar simulations with thicker disks \citep{McKinney2012}.
In the initially SANE run, the yearly average of $\phi_{\rm BH}$ first reaches 50 at $t = 1.12 \times 10^5\,r_{\rm g}/c$, returns to 26 at $1.34 \times 10^5\,r_{\rm g}/c$, and remains above 50 after $1.92 \times 10^5\,r_{\rm g}/c$.

The PA varies in all of these states.
Over the 16~yr windows that lie entirely within each phase of the initially SANE run, the median rms of the PA declines from $5.0^\circ$ in its first 60~yr, in which $\phi_{\rm BH} < 20$, to $3.3^\circ$ in its final 56~yr, in which $\phi_{\rm BH}$ remains above 50. This decline is seen in the approaching jet only.
Its counter-jet (Section~\ref{sec:images}) varies as much as the approaching jet before $\phi_{\rm BH}$ first reaches 50, but more afterward (Section~\ref{sec:limits} and Appendix~\ref{app:azimuth}).

Periods close to the reported one likewise occur in both accretion states. In the initially SANE run, 11 of the windows with a period between 8.4 and 14~yr (Section~\ref{sec:periodic}) lie before $\phi_{\rm BH}$ first reaches 50 and 23 after it; one window begins before that time and ends after it.

We detect no response of the PA to individual flux eruptions. The MAD run contains 74 eruptions (Section~\ref{sec:eruptions}), on average one every 3.1~yr. Over the $1000\,r_{\rm g}/c$ that follow an eruption, the PA differs from its median before the eruption by $4.8^\circ$ on average, no more than after random times ($5.5^\circ \pm 0.5^\circ$).
In the initially SANE run, we exclude the episode between $t = 1.24 \times 10^5\,r_{\rm g}/c$ and $1.42 \times 10^5\,r_{\rm g}/c$, in which $\phi_{\rm BH}$ temporarily declines from 51 to 26 through four eruptions and the PA reaches its largest excursion; this event is discussed separately below. After the remaining nine eruptions, the PA changes by $1.9^\circ$ on average over $1000\,r_{\rm g}/c$, no more than after random times ($2.4^\circ \pm 0.5^\circ$), and likewise no more when measured up to $6000\,r_{\rm g}/c$ later.
Changes of the PA that begin at the maximum of $\phi_{\rm BH}$ would be detected from $15^\circ$ in the MAD run and $8^\circ$ in the initially SANE run. Changes that begin some $350\,r_{\rm g}/c$ later, when the base of the jet in the MAD run tilts most strongly, would be detected only from $20^\circ$ and $10^\circ$ (Appendix~\ref{app:eruptions}), over the later interval of Section~\ref{sec:eruptions}, in which the PA again changes no more after eruptions than after random times ($5.8^\circ$ against $6.2^\circ \pm 0.5^\circ$, and $2.3^\circ$ against $2.9^\circ \pm 0.6^\circ$). In the MAD run, the test therefore cannot exclude that eruptions change the PA by as much as the reported amplitude.

In the excluded episode of the initially SANE run, the PA reaches the largest excursion of the run, $34^\circ$ from its mean, at $t = 1.33 \times 10^5\,r_{\rm g}/c$, and turns back as $\phi_{\rm BH}$ reaches its minimum. The excursion coincides with a tilt of the disk: between $t = 1.29$ and $1.33 \times 10^5\,r_{\rm g}/c$, the axis of the disk at 50--$100\,r_{\rm g}$ is inclined to the spin axis by $9^\circ$, more than twice its median inclination, and both jets tilt with it (Appendix~\ref{app:jet3d}).
Together, these results show that, in these runs, the wobble is not specific to the MAD state and that, apart from this episode, it is not detectably associated with individual flux eruptions.

\subsection{The Wobble in Three Dimensions} \label{sec:jet3d}

At the base of the jet, the jet axis is tilted from the spin axis by a median of 5.1--$5.7^\circ$ in the MAD run and 4.0--$4.6^\circ$ in the initially SANE run (Section~\ref{sec:jet3dmethod}). Because the direction of this tilt changes, the time-averaged axis lies much closer to the spin axis: averaged over the interval analyzed, the axis at 5--$50\,r_{\rm g}$ lies within $0.7^\circ$ of the spin axis in the MAD run and within $1.7^\circ$ in the initially SANE run, and the direction of the angular momentum of the disk gas with $\sigma < 1$ at 10--$45\,r_{\rm g}$ within $0.8^\circ$ and $1.6^\circ$. On average, both accretion flows and the bases of their jets are therefore aligned with the BH spin.

\begin{figure}[t!]
\plotone{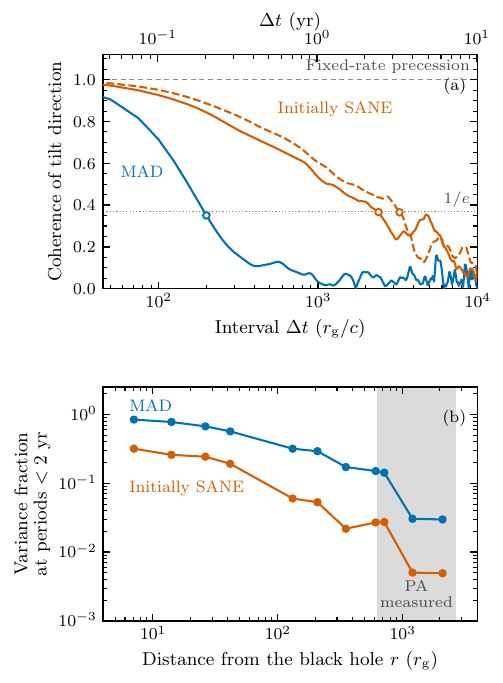}
\caption{Tilt of the jet from the spin axis in the MAD (blue) and initially SANE (orange) runs. (a)~Coherence of the direction of the tilt at the base of the jet (10--$20\,r_{\rm g}$) vs.\ the time $\Delta t$ between the two directions compared (Section~\ref{sec:jet3dmethod}); the initially SANE run is divided at $t = 1.15 \times 10^5\,r_{\rm g}/c$, close to when its yearly average of $\phi_{\rm BH}$ first reaches 50, into the parts after (solid) and before (dashed). A tilt that precesses at a fixed rate keeps a coherence of 1 (gray dashed line). Circles mark where the coherence first falls below $1/e$ (dotted line). (b)~Fraction of the variance at periods shorter than 2~yr in the component of the tilt that changes the PA, over the interval analyzed, vs.\ the distance of each radial shell from the BH; the gray band marks where the PA is measured. The direction of the tilt loses its coherence within about one turn.
\label{fig:jet3d}}
\end{figure}

The direction in which the base of the jet tilts is not fixed but drifts about the spin axis in the same direction as the disk rotates. It advances at about the Keplerian angular velocity at $19\,r_{\rm g}$ in the MAD run and at 44--$57\,r_{\rm g}$ in the initially SANE run (Appendix~\ref{app:jet3d}). This drift is irregular, however. At 10--$20\,r_{\rm g}$, the coherence of the direction of the tilt (Equation~(\ref{eq:coherence})) falls below $1/e$ within $200\,r_{\rm g}/c$ in the MAD run but only after $2400\,r_{\rm g}/c$ in the initially SANE run once $t > 1.15 \times 10^5\,r_{\rm g}/c$ (and $3250\,r_{\rm g}/c$ before; Figure~\ref{fig:jet3d}a). By then, the direction has advanced by about a third of a turn in the MAD run and by about one turn in the initially SANE run, so that it loses its coherence within about one turn.

\begin{figure*}[ht!]
\plotone{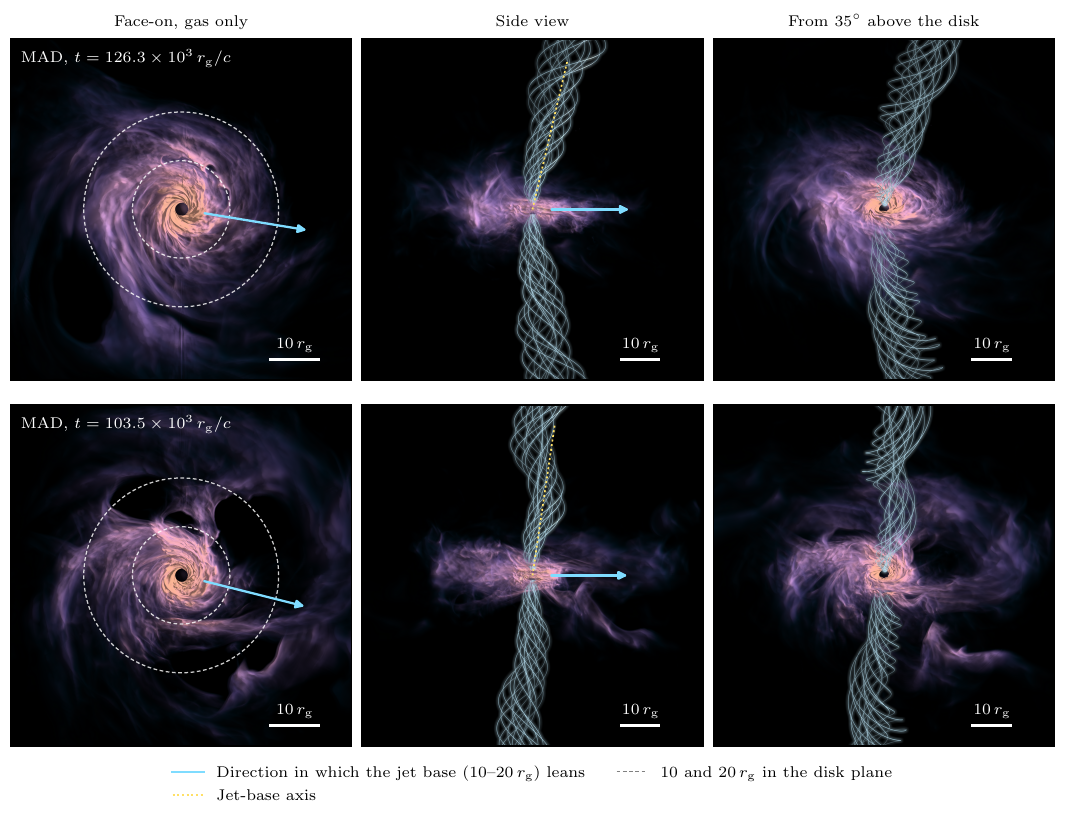}
\caption{Volume renderings of the inner accretion flow and the base of the jet in the MAD run at $t = 1.263 \times 10^5$ (top) and $1.035 \times 10^5\,r_{\rm g}/c$ (bottom), seen face-on with the gas only (left), from the side (middle), and from $35^\circ$ above the disk (right). Colors show the gas density, from low (blue and purple) to high (orange and white), and pale blue curves the magnetic field lines of the jets, traced from just outside the event horizon. Dashed circles (left) mark 10 and $20\,r_{\rm g}$ in the disk plane. Light blue arrows (left and middle) point in the direction in which the jet base at 10--$20\,r_{\rm g}$ leans, and the yellow dotted line (middle) follows the axis of the jet base. Bars mark $10\,r_{\rm g}$. These two snapshots were chosen for their strong asymmetry and for the direction in which the jet base leans. The jet base is tilted by $13^\circ$ (top) and $9^\circ$ (bottom) and leans nearly directly away from the high-pressure side of the inner disk, the side at 10--$20\,r_{\rm g}$ where the total pressure, $p_{\rm gas} + p_{\rm mag}$, is highest: in azimuth about the spin axis, the lean lies $160^\circ$ (top) and $163^\circ$ (bottom) from the high-pressure side. Such a lean is not typical of the MAD run. Over all snapshots between $t = 5 \times 10^4$ and $1.6 \times 10^5\,r_{\rm g}/c$, the lean lies on average $118^\circ$ from the high-pressure side and within $20^\circ$ of directly opposite it in only 12\% of snapshots, about as often as a randomly chosen direction (11\%).
\label{fig:lopsided}}
\end{figure*}

In both runs, the tilt of the jet base at 10--$20\,r_{\rm g}$ is also weakly associated with a lopsided inner disk (e.g., Figure~\ref{fig:lopsided}).
The base tends to lean away from the side of the disk with the highest total pressure, by about $170^\circ$ in the initially SANE run after $t = 1.15 \times 10^5\,r_{\rm g}/c$ but by only 120--$130^\circ$ in the MAD run and earlier in the initially SANE run (Appendix~\ref{app:jet3d}).

Farther out, the tilt retains mainly its slow variations. For the component of the tilt that changes the PA, the fraction of the variance at periods shorter than 2~yr, which yearly sampling cannot resolve, falls from 84\% at 5--$10\,r_{\rm g}$ to 3\% at 860--$2600\,r_{\rm g}$ in the MAD run and from 32\% to 0.5\% in the initially SANE run (Figure~\ref{fig:jet3d}b).
The PA at 0.7--3~mas therefore records mainly the slow, stochastic wandering of the jet's direction rather than the rapid motion of its base.

The origin of this slow wandering differs between the two runs. In the MAD run, the direction of the jet at 600--$2600\,r_{\rm g}$ partly follows that of its base, with correlation coefficients of 0.29--0.63 against chance levels of 0.13--0.20. The correlation peaks at delays of 1000--$2700\,r_{\rm g}/c$ that increase with distance, as expected for changes that travel outward from the base at approximately 0.8--$0.9\,c$ (Appendix~\ref{app:jet3d}). In the initially SANE run, by contrast, the direction of the jet at 600--$2600\,r_{\rm g}$ correlates only weakly, if at all, with that of its base and instead follows the tilt of the inner disk.
The approaching jet follows the disk at 20--$45\,r_{\rm g}$ out to 600--$2600\,r_{\rm g}$, most closely when the disk leads by 1700--$3900\,r_{\rm g}/c$ (correlation coefficients of 0.56--0.61, against chance levels of 0.31--0.35), so that the disk tilts before the jet does.

In the MAD run, flux eruptions increase the tilt of the jet, but a response is detected only within $35\,r_{\rm g}$ of the BH (Appendix~\ref{app:jet3d}).
In the initially SANE run, the nine eruptions tested in Section~\ref{sec:state} produce no significant change in the tilt at any distance.

\section{Discussion} \label{sec:discussion}

\subsection{Comparison with Observations} \label{sec:obs}

When observed in the same way as the M87 jet, the jets in our high-resolution, ideal GRMHD simulations of aligned accretion flows vary by at least as much in most 16~yr records (Section~\ref{sec:wobble}). A period close to 11~yr, or even a strong preference for a periodic model, arises in these records about as often as in aperiodic noise with the same power spectrum (Section~\ref{sec:periodic}).

These comparisons follow the observational measurement but differ from it in three respects. First, our PA is the center of a single ridge, whereas that of the limb-brightened M87 jet is the midpoint between its two limbs (Section~\ref{sec:pa}); because our ridge follows the projected axis of the $\sigma > 1$ jet, the two coincide if the jet tilts as a whole, so that both limbs move with its axis, as we assume. Second, the simulated PAs contain no measurement noise and are averaged over uniformly sampled images, whereas each observed yearly PA combines a varying number of noisy epochs. Third, the reported amplitude describes a systematic oscillation of the PA over 2000--2022 \citep{Cui2023}, whereas the peak-to-peak variation of a simulated window also includes non-periodic changes from one year to the next.

In addition, the simulated amplitudes depend on the adopted viewing angle. A tilt of the jet within the plane containing the spin axis and the line of sight changes only its inclination to the line of sight and leaves the PA unchanged. A small tilt $\delta$ out of this plane, however, changes the PA by approximately $\delta / \sin\theta_{\rm v} = 3.4\,\delta$, because the jet is viewed close to its axis. The median window rms of $5.3^\circ$ and $4.0^\circ$ thus correspond to rms tilts out of this plane of only $1.6^\circ$ and $1.2^\circ$. Projection alone makes the PA variations scale as $1/\sin\theta_{\rm v}$.
Our images are computed for $\theta_{\rm v} = 17^\circ$, whereas the viewing angle inferred for the M87 jet is $17.2^\circ \pm 3.3^\circ$ \citep{Mertens2016}. Within this range, the simulated amplitudes would be 22\% larger at $13.9^\circ$ and 17\% smaller at $20.5^\circ$; even at $20.5^\circ$, the median peak-to-peak variations of the windows, approximately $16^\circ$ in the MAD run and $11^\circ$ in the initially SANE run, would still equal or exceed the reported amplitude of approximately $10^\circ$.

The speed at which the variations travel outward is comparable to the observed one. Over 10~yr stretches of the simulations, changes of the PA travel outward at 0.80--$0.92\,c$ in the MAD run and 0.73--$0.99\,c$ in the initially SANE run (16th to 84th percentiles), a range that includes or approaches the approximately $0.77\,c$ of the transverse displacement of the M87 jet at 2--8~mas \citep{Walker2018}.

Our results do not exclude precession of the M87 jet. A compact accretion disk that is misaligned with the BH spin could precess together with a curved jet and produce the observed variation \citep{CuiLin2025}, a configuration that our simulations, whose accretion flows are aligned with the spin, test only for the small tilts of the inner disk that develop on their own (Appendix~\ref{app:azimuth}).
By its amplitude and apparent period alone, a single 16~yr record cannot distinguish between precession and a wobble. Records that also share the close periodic fit of the observed record are, however, rare in the simulations: none of the 442 windows of the approaching jets seen by the observer at $0^\circ$ azimuth, and only 17 of the 2652 windows over all three azimuths and both jets, combine it with the amplitude and the apparent period of the observed variation (Appendix~\ref{app:azimuth}).

A longer record would help to distinguish between precession and a wobble \citep{Walker2018, CuiLin2025}. Under precession, the period remains the same as the record lengthens. In the simulations, by contrast, no period persists (Section~\ref{sec:periodic}).
The one exception is the final 30~yr of the initially SANE run, in which the jet axis circles a direction about $3^\circ$ from the spin axis, in the same direction as the disk rotates, with a period of 12.6~yr for more than two cycles, following a similar rotation of the slightly tilted inner disk; no comparable rotation of the jet occurs elsewhere in either run (Appendix~\ref{app:azimuth}). Because this rotation lasts until the end of the run, extending the simulation would be necessary to show whether it persists or loses its coherence. Continued monitoring of the M87 jet over several more cycles of the reported period would therefore test whether its period persists.

\subsection{Physical Origin of the Wobble} \label{sec:origin}

In the MAD run, the aperiodic variations of the PA can be traced in part to the base of the jet, and in the initially SANE run to the tilt of the inner disk (Section~\ref{sec:jet3d}). Although the tilt of the jet base drifts about the spin axis in the same direction as the disk rotates, this motion, unlike precession, does not keep time: the direction of the tilt loses its coherence within about one turn, so that on longer timescales it varies stochastically rather than periodically, and only the slow part of this variation reaches the region where the PA is measured.

The tilt is associated with asymmetries of the surrounding disk. In both runs, the inner disk is lopsided, with one side at higher total pressure than the other. The base of the jet tends to lean away from that side, though by only about $120^\circ$ in the MAD run. This association, however, is weak (Appendix~\ref{app:jet3d}).

In the MAD run, the base of the jet tilts further from the spin axis after flux eruptions (Sections~\ref{sec:state} and \ref{sec:jet3d}). Flux eruptions also tilt the base of the jet in other simulations of MADs \citep{Chatterjee2025}; in our runs, however, an average response is detected only within the inner $35\,r_{\rm g}$, far closer to the BH than the region where the PA is measured (627--$2687\,r_{\rm g}$), in which no response to eruptions is detected.

The one exception is the largest excursion of the initially SANE run, which coincides with the temporary decline of $\phi_{\rm BH}$ from 51 to 26 and with a tilt of the disk (Section~\ref{sec:state}).
After $\phi_{\rm BH}$ first reaches 50 in this run, the inner disk is tilted further from the spin axis when $\phi_{\rm BH}$ is lower, by approximately $6^\circ$ for $\phi_{\rm BH} = 20$--45, which occurs mostly during this episode, against $2^\circ$ for $\phi_{\rm BH} \geq 55$ (Appendix~\ref{app:jet3d}). This relation may reflect magneto-spin alignment, in which magnetic torques hold the inner disk aligned with the BH spin out to a radius that grows with the normalized magnetic flux on the BH, $\phi_{\rm BH}$ \citep{McKinney2013}. By removing flux, eruptions would shrink this aligned region and allow the inner disk, and with it the jets, to tilt. During the episode, $\phi_{\rm BH}$ indeed falls mainly because the flux on the BH falls (Appendix~\ref{app:jet3d}). Whether the tilted disk deflects the jets, or both respond to the same disturbance, cannot be established from a single episode.

The apparent periods of the PA are, moreover, often much longer than the interval between eruptions. In the MAD run, eruptions recur every 3.1~yr on average and the yearly PA remains correlated over only approximately 2~yr (Appendix~\ref{app:models}), yet 41\% of its windows show an apparent period of 6--20~yr. A short timescale of the underlying variability thus does not preclude apparent periods of a decade in a record of 16~yr.

\subsection{Limitations} \label{sec:limits}

The principal limitation of this work is its emission model. We image $b^2$ in the spine of the jet, where $\sigma > 3$, without radiative transfer, so that the images trace the magnetic energy density of the spine rather than its synchrotron emission. Radiative transfer would determine which part of the jet produces the 43~GHz emission, and hence which part the observed PA traces. In radiative GRMHD models of the M87 jet with a MAD around a BH of the same spin, viewed at $17^\circ$, most of the radio flux appears to come from gas with $1 < \sigma < 10$ \citep{Chael2019}.

The emission of the spine imaged here is particularly uncertain, because the density and temperature of the most magnetized gas are set by numerical floors.
Radiative-transfer models of GRMHD simulations therefore exclude gas above a cutoff in $\sigma$, and the models that best reproduce the broadband spectrum and the 86~GHz structure of the M87 jet exclude all gas with $\sigma > 3$ \citep{CruzOsorio2022, Fromm2022}. Although our emission proxy, $b^2$, is independent of the density and temperature imposed by the floors, it is evaluated only for the gas that these models exclude.
As a test, we also imaged $b^2$ in the gas with $1 < \sigma < 10$ instead of $\sigma > 3$, for one window of each run. This changes the yearly PAs by only 0.4--$0.5^\circ$ rms, the amplitude and error-weighted periodogram period of each window by at most 8\%, and its $\Delta{\rm BIC}$ by at most~2. Such small changes can still move a window across a threshold: in the window of the initially SANE run, the period of the fitted sinusoid moves from 13.9 to 14.3~yr, so that the window no longer passes both tests.

Radiative transfer would also introduce Doppler boosting, which favors the parts of the jet moving closest to the line of sight, and synchrotron self-absorption, which is significant mainly near the core. In a rotating jet, as M87's may be \citep{Mertens2016}, boosting also brightens the side that moves toward the observer; a steady asymmetry of this kind would offset the PA without changing its variations, whereas changes of the asymmetry as the jet tilts are not captured by our images. Ideally, the PA would therefore be measured in synthetic VLBI images computed by radiative transfer over decades of simulated time and out to 3~mas, including the light-travel delays along the jet.

Beyond the emission model, the simulations themselves cover a limited range of conditions. Both runs have a single, prograde BH spin, $a = 0.9375$, and are imaged at a single angle to the spin axis (Section~\ref{sec:obs}). They also differ from each other in their adiabatic index, in the size of their initial tori, and in the geometry of their initial magnetic fields (Section~\ref{sec:sims}), so that differences between them cannot be attributed to the accretion state alone. Their tori, moreover, drain as the simulations proceed. In the initially SANE run, the resulting decline of the accretion rate accounts for the rise of $\phi_{\rm BH}$ (Section~\ref{sec:state}).

The resolution of our analysis adds a further source of uncertainty. Where the PA is measured, the simulations resolve the jet with about 30--60 cells across its half-opening angle, whereas the downsampled data from which we compute the images have only a few (Section~\ref{sec:images}). The PA variations correspond to tilts of 1.2--$1.6^\circ$, comparable to these cells (0.9--$1.9^\circ$). Images computed from data sampled twice as finely nevertheless give nearly the same statistics (Appendix~\ref{app:pa}). In the simulations themselves, resolution is lowest in the final phase of the initially SANE run, when about half of the region in which the PA of the approaching jet is measured is evolved at a coarser refinement level than the counter-jet, although the jet still spans more than 20 cells across its half-opening angle there. We have not tested whether the PA variability is converged with respect to the resolution of the simulations.

Our correction for the light-travel delays assigns each column of a delay-corrected image a single emission time, neglecting delays of up to 0.8~yr between the axis and the edge of the jet and of up to 1.6~yr between its two edges, although the imaged gas, with $\sigma > 3$, lies closer to the axis, where these delays are smaller. Each run, finally, provides only 13 non-overlapping windows, so that the fractions reported in Section~\ref{sec:periodic} rest on few independent records.

\section{Conclusions} \label{sec:conclusions}

From two GRMHD simulations of accretion flows aligned with the BH spin, we computed synthetic images of the jet at the viewing angle of the M87 jet and measured its PA with the procedure used for the observations. Our main conclusions are as follows.
{\setlength{\leftmargini}{1.6em}\renewcommand{\labelenumi}{(\arabic{enumi})}
\begin{enumerate}
\item The PA of a jet from an aligned accretion flow varies continually and, in most 16~yr windows, by at least as much as that of the M87 jet. Its median window rms is $5.3^\circ$ in the MAD run and $4.0^\circ$ in the initially SANE run, larger than the $3.5^\circ$ rms of a sinusoid with the reported amplitude.
\item An apparent period within about 25\% of the reported 11~yr occurs in 14--16\% of the 16~yr windows, about as often as in aperiodic noise with the same power spectrum.
\item Neither full simulated series favors a periodic signal over red noise. In 16~yr windows, a periodic model with a period of 6--16~yr is nonetheless strongly preferred in 3\% of the windows of the MAD run and 13\% of those of the initially SANE run, about as often as in aperiodic noise with the same power spectrum.
\item The observed record follows its periodic fit closely. None of the 442 windows of the approaching jets seen by the observer at $0^\circ$ azimuth, and only 17 of the 2652 windows over all three azimuths and both jets, combine such a close fit with the reported amplitude and an apparent period within about 25\% of 11~yr.
\item The origin of the variations differs between the runs. In the MAD run, the direction of the jet where the PA is measured correlates in part with the tilt of the jet base, whose direction drifts about the spin axis in the same direction as the disk rotates, but without a fixed period. Only the slow part of this motion reaches the distances at which the PA is measured (Figure~\ref{fig:jet3d}). In the initially SANE run, the direction of the jet correlates instead with the tilt of the inner disk.
\item In the MAD run, flux eruptions transiently increase the tilt of the jet base within $35\,r_{\rm g}$, but apart from one episode in the initially SANE run, they produce no detectable response of the PA. The test excludes changes of $10^\circ$ or more in the initially SANE run, whereas in the MAD run the intrinsic variation of the PA is large enough to hide changes as large as the reported amplitude (Section~\ref{sec:state}).
\end{enumerate}}

In 16~yr records of jets from aligned accretion flows, an apparent period close to 11~yr and a preference for a periodic model both occur, so neither feature would require the M87 jet to precess. The close periodic fit of the observed record is rarer: the PA of the M87 jet scatters less about a smooth cycle than in most simulated records. Our results thus do not exclude precession. Precession keeps a fixed period, whereas the periods that appear in the simulated records do not persist over the full series. Continued monitoring of the M87 jet would therefore distinguish precession from a wobble.

\begin{acknowledgments}
An award of computer time was provided by the Innovative and Novel Computational Impact on Theory and Experiment (INCITE), and the OLCF Director’s Discretionary Allocation programs under award AST178. ML was supported by the NASA Hubble Fellowship Program fellowships, NSF grants AST-2407809 and AST-2606780, and NASA grant 80NSSC22K0817. CB and GVG were supported by NASA grant 80NSSC22K0817.
\end{acknowledgments}

\begin{contribution}
GVG performed the analysis and wrote the manuscript. ML performed the simulations. CB and ML advised the project and provided feedback on the analysis and the manuscript.
\end{contribution}

\software{NumPy \citep{Harris2020}, SciPy \citep{Virtanen2020}, Matplotlib \citep{Hunter2007}, Astropy \citep{Astropy2013, Astropy2018, Astropy2022}}

\section*{AI disclosure}
Generative AI tools were used, under the supervision of the authors, to assist in writing analysis code and drafting the manuscript. The tools used were Claude (Anthropic) and Codex (OpenAI). All outputs were thoroughly checked and revised by the authors, who bear full responsibility for the final manuscript.

\appendix

\section{Synthetic Images and Position-Angle Measurement} \label{app:pa}

\begin{deluxetable*}{lcccccc}
\tablecaption{Position-Angle Statistics for Three Azimuths of the Observer
\label{tab:azimuth}}
\tablehead{\colhead{} & \multicolumn{3}{c}{MAD} & \multicolumn{3}{c}{Initially SANE} \\
\cline{2-4} \cline{5-7}
\colhead{Azimuth} & \colhead{$0^\circ$} & \colhead{$45^\circ$} & \colhead{$90^\circ$} & \colhead{$0^\circ$} &
\colhead{$45^\circ$} & \colhead{$90^\circ$}}
\startdata
\sidehead{Approaching jet}
Median window rms (deg) & 5.3 & 5.0 & 5.2 & 4.0 & 4.0 & 4.8 \\
Windows with period 6--20 yr & 41\% & 40\% & 43\% & 53\% & 64\% & 43\% \\
Windows with period 8.4--14 yr & 14\% & 13\% & 19\% & 16\% & 19\% & 18\% \\
Windows with $\Delta$BIC $< -5$ & 12\% & 13\% & 12\% & 37\% & 48\% & 53\% \\
Windows passing both tests & 0.5\% & 0.0\% & 0.9\% & 1.8\% & 6.3\% & 14.5\% \\
\sidehead{Counter-jet}
Median window rms (deg) & 5.9 & 5.6 & 5.6 & 5.8 & 4.9 & 4.4 \\
Windows with period 6--20 yr & 46\% & 53\% & 48\% & 48\% & 57\% & 57\% \\
Windows with period 8.4--14 yr & 14\% & 18\% & 20\% & 14\% & 27\% & 22\% \\
Windows with $\Delta$BIC $< -5$ & 23\% & 19\% & 21\% & 45\% & 55\% & 38\% \\
Windows passing both tests & 0.9\% & 1.8\% & 2.7\% & 5.0\% & 15.4\% & 5.4\% \\
\enddata
\end{deluxetable*}

\begin{figure*}[ht!]
\plotone{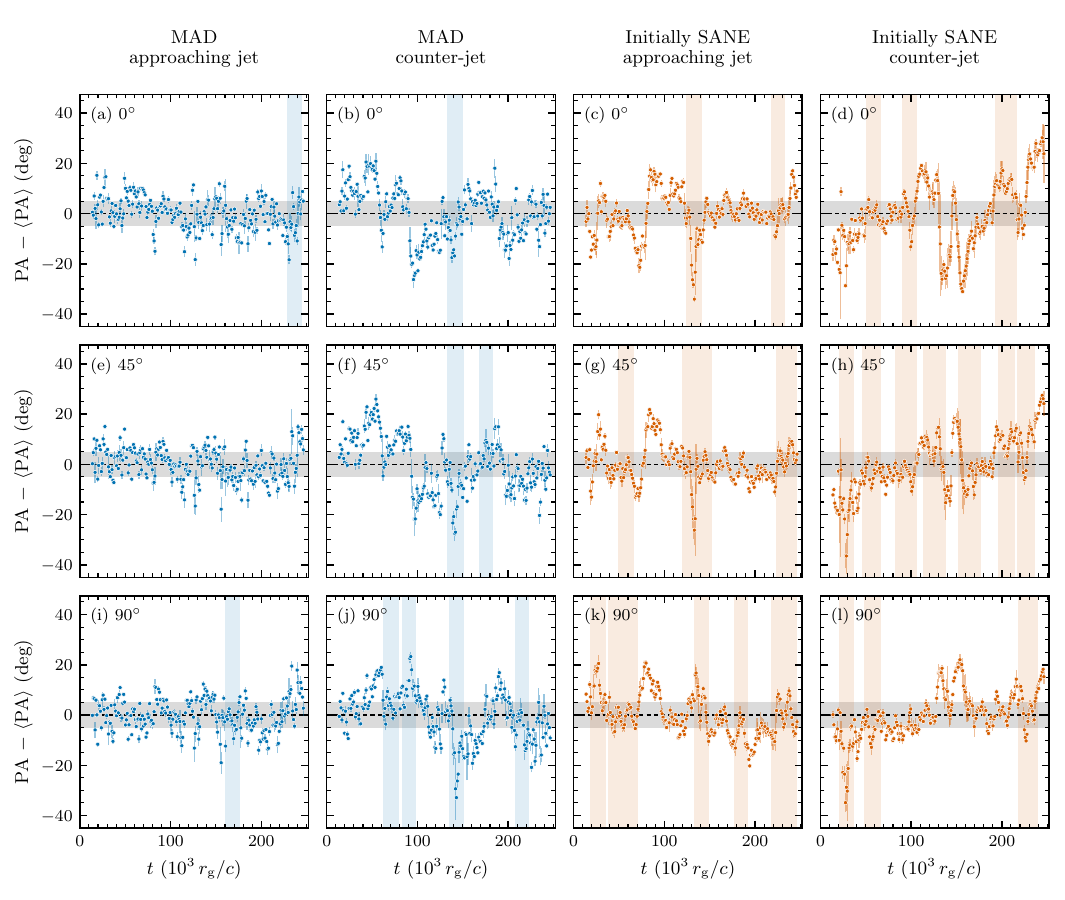}
\caption{Same as Figure~\ref{fig:pa_timeseries}, but for observers at the same inclination, $\theta_{\rm v} = 17^\circ$, and at azimuths of $0^\circ$ (top row; the observer of Figure~\ref{fig:pa_timeseries}), $45^\circ$ (middle row), and $90^\circ$ (bottom row) about the spin axis. Columns show, from left to right, the approaching jet and the counter-jet of the MAD run and of the initially SANE run, each series relative to its own time average, with the azimuths of the counter-jets measured about their own axes; the epoch marks and the dotted line are omitted, and the shading marks the windows that pass both tests at each azimuth. Table~\ref{tab:azimuth} lists the statistics of each series. The amplitude of the variations is similar at the three azimuths, whereas the number of windows that pass both tests is not.
\label{fig:azimuth}}
\end{figure*}

We compute each synthetic image from a reduced snapshot, downsampled by a factor of 4 in $r$ and 8 in $\theta$ and $\phi$ (Section~\ref{sec:images}). To evaluate Equation~(\ref{eq:image}), we set $b^2$ to zero in the simulation cells with $\sigma \leq 3$ and interpolate $b^2$ linearly in $r$, $\theta$, and $\phi$ onto a $500 \times 416 \times 333$ Cartesian grid, with 500 points along the line of sight over $0 \leq \ell \leq 4000\,r_{\rm g}$ and $416 \times 333$ pixels across it. We then integrate along the line of sight using the trapezoidal rule.

To test whether the downsampling affects our results, we recomputed the images of one 16~yr window of each run from data sampled twice as finely. The yearly PAs change by less than $0.1^\circ$ rms; the rms, peak-to-peak variation, and periods of the windows, by at most 3\%; and neither test outcome changes.

Because the simulated images contain no measurement noise, the uncertainty of each yearly PA, $\sigma_{\rm sub}$, measures how much the jet bends between the subregions, whose PAs differ while a change in the direction of the jet travels outward through them. We impose no minimum on $\sigma_{\rm sub}$, whose median is $1.3^\circ$ in the MAD run and $1.1^\circ$ in the initially SANE run. Test~1, which weights each PA by $\sigma_{\rm sub}^{-2}$, therefore gives the most weight to the few years in which the jet is nearly straight. With equal weights, as in the noise records that calibrate Test~1, the windows of the MAD run show periods of 6--20~yr and 8.4--14~yr as often as noise with the same PSD, while the results of the initially SANE run barely change (Section~\ref{sec:periodic}).

\section{Dependence on the Observer's Azimuth} \label{app:azimuth}

As described in Section~\ref{sec:images}, we repeat the full analysis, from the images to both tests, for observers at azimuths of $45^\circ$ and $90^\circ$ about the spin axis, for both the approaching jets and the counter-jets. Table~\ref{tab:azimuth} lists the results, and Figure~\ref{fig:azimuth} shows the yearly PAs. The amplitude of the variations and the frequency of apparent periods are similar at every azimuth, although in the initially SANE run the share of windows that strongly favor the periodic model rises from 37\% at $0^\circ$ to 53\% at $90^\circ$. No full series favors a periodic signal at any azimuth, with $\Delta{\rm BIC}$ between $+0.1$ and $+7.0$.

The fraction of windows that pass both tests, by contrast, depends strongly on the azimuth. For the approaching jet of the initially SANE run, most of the windows that pass at $90^\circ$ lie in its early, weakly magnetized phase or in its final 30~yr, whereas most of those that pass at $45^\circ$ overlap the episode of its largest excursion (Section~\ref{sec:state}). Over all three azimuths and both jets, 17 of the 2652 windows (0.6\%) combine a swing of 8--$12^\circ$ and a period between 8.4 and 14~yr with a close sinusoidal fit (reduced $\chi^2 \leq 2$; Section~\ref{sec:periodic}). All 17 lie in the initially SANE run, and all but one are windows of its counter-jet; six of these counter-jet windows also pass both tests. With $1^\circ$ added in quadrature to every simulated uncertainty, as an allowance for measurement noise, 59 windows (2.2\%) satisfy all three properties.

In the initially SANE run, after $\phi_{\rm BH}$ first reaches 50, both jets lean by 3--$4^\circ$ in the plane that contains the spin axis and the line of sight, so that the approaching jet makes an angle of about $21^\circ$ with its line of sight and the counter-jet one of about $14^\circ$, near the two ends of the range of viewing angles inferred for M87 (Section~\ref{sec:obs}). A tilt out of this plane therefore changes the PA of the counter-jet about 1.5 times as much as that of the approaching jet, which accounts for part of the larger variability of the counter-jet (Section~\ref{sec:state}).

Observers at $0^\circ$ and $90^\circ$ see the PA change with perpendicular components of the tilt of the jet (Section~\ref{sec:jet3dmethod}), so the two PA series together show how the jet axis moves. If the jet axis circles at a steady rate, both series are sinusoids with the same period, shifted from each other by a quarter cycle. This pattern occurs in only one interval, the final 30~yr of the initially SANE run, where the two series follow sinusoids with a period of 12.6~yr for more than two cycles, and these sinusoids account for about half of their variation. There, the jet axis sweeps a cone with a half-opening angle of about $2^\circ$ around a fixed direction about $3^\circ$ from the spin axis. The rotation axis of the inner disk at 20--$45\,r_{\rm g}$ sweeps a similar cone with about the same period, and the jet at 600--$2600\,r_{\rm g}$ follows the disk 1.7--3.4~yr later. The run ends during this interval, so we cannot tell whether this circling would keep its period, as precession requires, or lose its coherence, as the tilt does elsewhere in both runs. What drives this motion remains unclear.

\begin{figure*}[t!]
\plotone{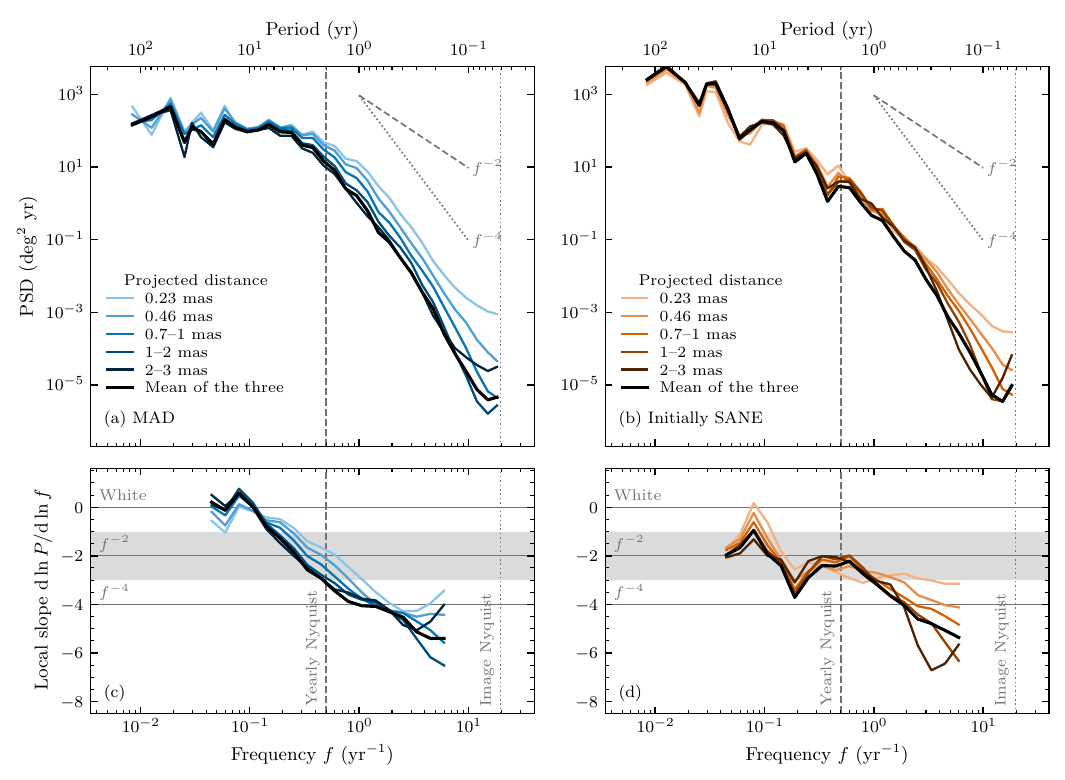}
\caption{Power spectra of the jet direction measured in every delay-corrected image ($25\,r_{\rm g}/c$ apart), without yearly averaging, in (a) the MAD run and (b) the initially SANE run, and (c) and (d) their local logarithmic slopes. Each line is the spectrum at one distance from the BH, from light (nearest) to dark (farthest): the angle of the brightness ridge at projected distances of 0.23 and 0.46~mas, and the PAs of the three subregions. The ridge angle is the direction of the brightest point on a circle about the BH, located between the sampled angles with a parabola; at 0.23~mas, the beam smooths it strongly. All are measured in images convolved with the 0.5~mas beam. Black lines show the mean of the three subregion PAs. Gray lines show spectra proportional to $f^{-2}$ (dashed) and $f^{-4}$ (dotted) in (a) and (b), and slopes of 0 (white noise), $-2$, and $-4$ in (c) and (d), where the band marks slopes within 1 of $-2$. Vertical dashed and dotted lines mark the Nyquist frequencies of yearly sampling (0.5~yr$^{-1}$) and of the images (19.7~yr$^{-1}$).
\label{fig:spectra}}
\end{figure*}

\section{Details of the Power Spectra and of the Tests} \label{app:models}

\subsection{Power Spectra} \label{app:psd}

We fit the periodogram of each full yearly series by maximum Whittle likelihood \citep{Vaughan2010} with a power law,
\begin{equation}
P(f) = P_0\, f^{-\alpha} \left[\frac{\sin(\pi f)}{\pi f}\right]^2 + C ,
\label{eq:psd}
\end{equation}
where $f$ is the frequency in cycles per year, the squared factor accounts for the yearly averaging, and $C$ is a constant white-noise level. For the initially SANE run, a bent power law,
\begin{equation}
P(f) = \frac{P_0}{1 + (f/f_{\rm b})^{\alpha}} \left[\frac{\sin(\pi f)}{\pi f}\right]^2 + C ,
\label{eq:psdbent}
\end{equation}
lowers the BIC by 4.9 and is preferred, with $\alpha = 2.52$ at periods shorter than the break period, $1/f_{\rm b} = 31$~yr.

Figure~\ref{fig:spectra} shows the spectra of the jet direction measured every $25\,r_{\rm g}/c$, without yearly averaging. In the MAD run, the spectrum is flat at periods longer than about 6~yr and falls more steeply than $f^{-3}$ at periods shorter than 2~yr. The yearly series contains only periods longer than 2~yr, where this spectrum is mostly flat, and therefore has a shallow slope ($\alpha = 0.62$). In the initially SANE run, the spectrum falls approximately as $f^{-2.5}$ at periods of about 1--7~yr, as steeply as its yearly series ($\alpha = 2.52$), and shows no peak near 11~yr.

\subsection{Test 1}

The periodogram of Test~1 is computed without approximation, at frequencies evenly spaced between periods of 2.2 and 48~yr. To calibrate Test~1, we apply the same periodogram to synthetic records of noise with the PSD fitted to the MAD run and with each of the two PSDs fitted to the initially SANE run (Appendix~\ref{app:psd}), at least 4000 of each kind. We generate these records as yearly values with the method of \citet{Timmer1995}, which draws random Fourier amplitudes and phases for a given PSD.

\begin{figure*}[ht!]
\plotone{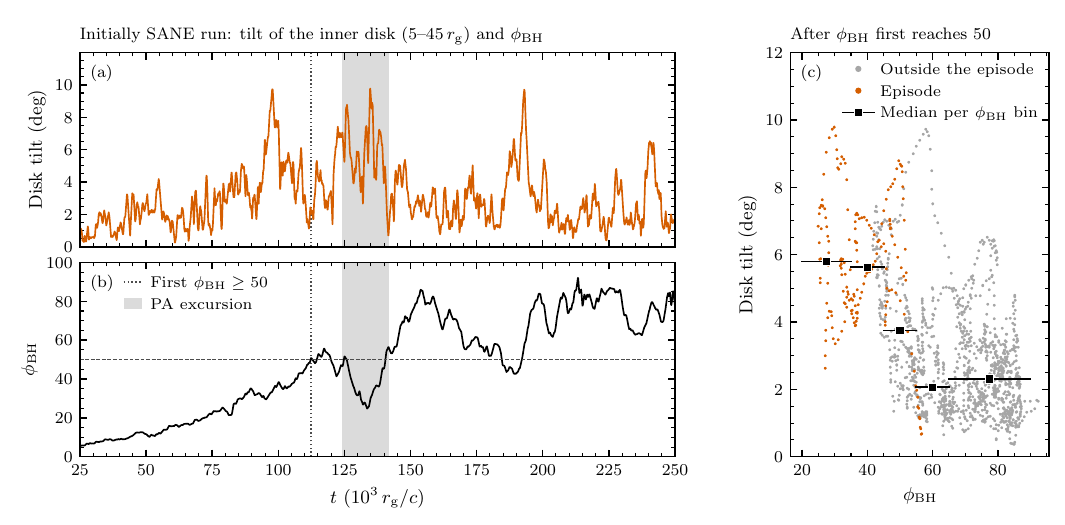}
\caption{Tilt of the inner disk of the initially SANE run and the magnetic flux on the BH. (a) Angle between the rotation axis of the disk and the spin axis, averaged over three shells between 5 and $45\,r_{\rm g}$ and over $500\,r_{\rm g}/c$, against time. (b) $\phi_{\rm BH}$ on the same time grid, with a dashed line at $\phi_{\rm BH} = 50$. In (a) and (b), the dotted vertical line marks when the yearly average of $\phi_{\rm BH}$ first reaches 50, and the gray band the episode of the largest PA excursion ($t = 1.24$--$1.42 \times 10^5\,r_{\rm g}/c$). (c) Tilt against $\phi_{\rm BH}$ after the yearly average of $\phi_{\rm BH}$ first reaches 50, outside the episode (gray) and during it (orange). Black squares mark the median tilt in each bin of $\phi_{\rm BH}$, whose width the horizontal bars show. Once $\phi_{\rm BH}$ has reached 50, the disk is tilted further from the spin axis when $\phi_{\rm BH}$ is lower.
\label{fig:disktilt}}
\end{figure*}

\subsection{Test 2}

In Test~2, the red-noise model describes the yearly PAs by a constant mean and a Gaussian process with covariance
\begin{equation}
C_{ij} = A^2 \exp\left(-\frac{|t_i - t_j|}{\tau}\right) + \left(\sigma_{{\rm sub},i}^2 + s^2\right) \delta_{ij} ,
\label{eq:covariance}
\end{equation}
where $t_i$ is the time of the $i$th yearly PA, $A$ and $\tau$ are the amplitude and correlation time of the red noise, and $\delta_{ij}$ is the Kronecker delta. The second term is white noise with variance $\sigma_{{\rm sub},i}^2 + s^2$, where the fitted constant $s$ allows for scatter in excess of the PA uncertainty $\sigma_{{\rm sub},i}$. The periodic model adds a sinusoid to the mean. Both models are fitted by maximizing their likelihood over all parameters jointly. Fitted to the full series, the correlation time is $\tau = 1.9$~yr in the MAD run and 11~yr in the initially SANE run.

The results of Test~2 depend in part on the assumed form of the red noise. With the Mat\'ern-3/2 covariance, which describes smoother red noise than the exponential covariance of Equation~(\ref{eq:covariance}) \citep[e.g.,][]{Aigrain2023}, both full series still favor red noise, with the periodic model being strongly preferred in 14\% of the windows of the MAD run and 28\% of those of the initially SANE run, against 12\% and 37\% with the exponential covariance, respectively. The window of the MAD run that passes both tests still does, as do the six counter-jet windows of Appendix~\ref{app:azimuth} that share the close fit of the observed record. The four initially SANE windows that pass both tests with the exponential covariance, however, no longer do.

Passing both tests does not require a period: with the exponential covariance, the synthetic noise records of Section~\ref{sec:timeseries} pass both tests in 2\% of cases with the PSD of the MAD run and in 5--9\% with that of the initially SANE run, against 0.5\% and 1.8\% of the simulated windows, respectively.

\subsection{Sensitivity of the Eruption Test} \label{app:eruptions}

The eruption test of Section~\ref{sec:eruptions} finds no response of the PA, but this result is meaningful only if a real response would have been detected. To determine the smallest response that the test detects, we add artificial responses of known size to the measured PAs and repeat the test. At each eruption, the PA of each subregion is shifted by a fixed angle, upward or downward at random, since the test measures the size of a change but not its direction. The response is assumed to start at the BH at the eruption and to travel outward along the jet at the speed given in Section~\ref{sec:eruptions}, so that each subregion is shifted only once the response reaches it. Each shift then fades over the time in which the PA measured loses its correlation, about 1~yr in the MAD run and 6~yr in the initially SANE run. With the shifts added, the test finds a response when the mean response after the eruptions exceeds that after 95\% of the sets of random times. A shift counts as detected if the test finds a response for at least 90\% of the random choices of the signs.

With this criterion, the test detects responses of at least $15^\circ$ in the MAD run and $8^\circ$ in the initially SANE run, the limits quoted in Section~\ref{sec:state}. If the response instead starts $350\,r_{\rm g}/c$ after the maximum, when the tilt of the jet base in the MAD run responds most strongly, the later interval of Section~\ref{sec:eruptions} detects responses of at least $20^\circ$ in the MAD run and $10^\circ$ in the initially SANE run. The earlier interval detects such a delayed response only if it is at least $25^\circ$ in the initially SANE run, and not at all in the MAD run for responses of up to $30^\circ$.

\section{Details of the Three-Dimensional Measurements} \label{app:jet3d}
\setcounter{equation}{0}

\begin{figure*}[ht!]
\plotone{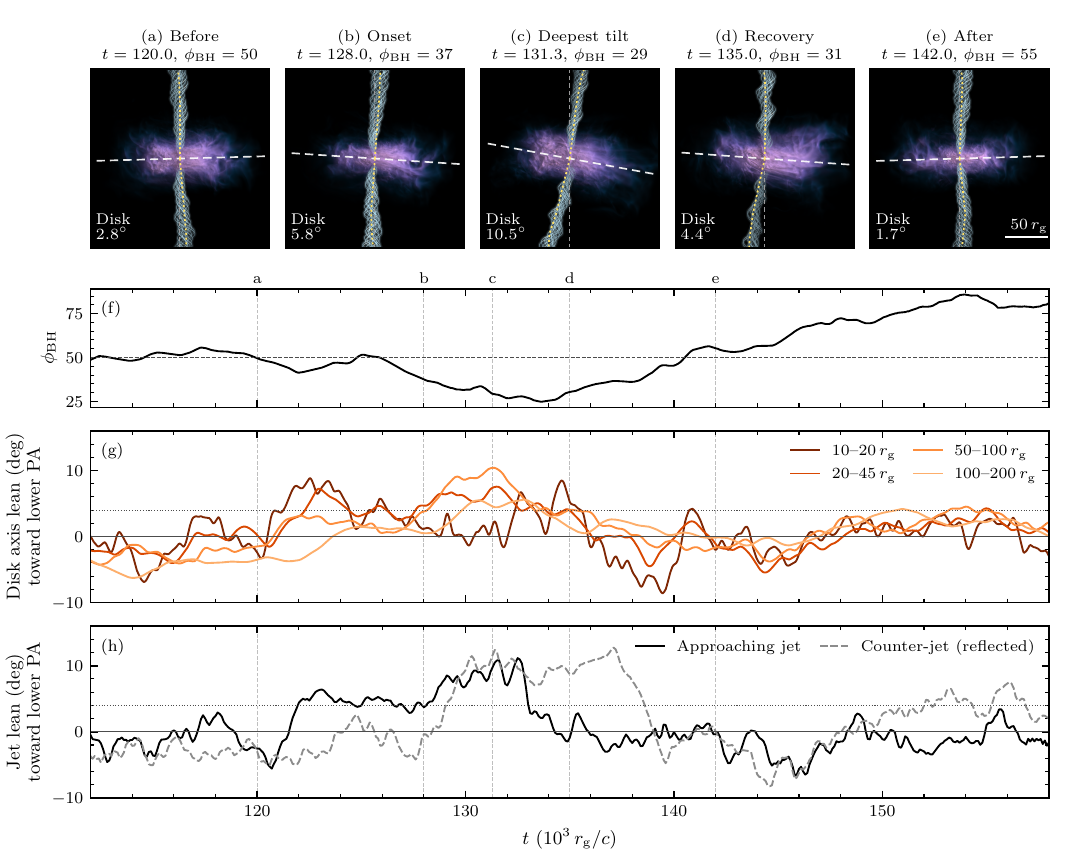}
\caption{The episode of the largest PA excursion in the initially SANE run. (a)--(e) Volume renderings of the gas density, from low (blue and purple) to high (orange and white), with the field lines of the jets (pale blue), before, during, and after the episode, each labeled with $t$ in units of $10^3\,r_{\rm g}/c$ and with $\phi_{\rm BH}$. The view is perpendicular to the plane of the tilt of the disk in (c)--(e), whereas in (a) and (b) part of the tilt lies along the line of sight. Each panel is $200\,r_{\rm g}$ wide, and the bar in (e) marks $50\,r_{\rm g}$. White dashed lines mark the disk plane at 50--$100\,r_{\rm g}$, whose full tilt is given at lower left, yellow dotted lines mark the jet axes at 50--$150\,r_{\rm g}$, and the gray dashed line marks the spin axis. (f) $\phi_{\rm BH}$, averaged over $500\,r_{\rm g}/c$, with a dashed line at 50. (g) Lean of the disk axis in the direction of the PA excursion, using the rotation axis at 10--20 and 20--$45\,r_{\rm g}$ and the normal to the disk plane at 50--100 and 100--$200\,r_{\rm g}$. (h) Lean of the approaching jet (solid) and of the counter-jet (dashed, direction reversed) at 100--$150\,r_{\rm g}$. Leans are averaged over $300\,r_{\rm g}/c$. Dotted lines in (g) and (h) mark $4^\circ$, and vertical dashed lines in (f)--(h) the times of (a)--(e). Tilts above $4^\circ$ appear first in the inner disk, then in the approaching jet, and last in the disk at 50--$100\,r_{\rm g}$. At the deepest point of the episode, both jets lean with the disk.
\label{fig:episode}}
\end{figure*}

\subsection{Correlations and Response to Eruptions}

For the correlations of Section~\ref{sec:jet3d} and of this appendix, we average both tilt series over $500\,r_{\rm g}/c$, subtract their means, and take the magnitude of their complex correlation coefficient, with each tilt written as a complex number. To estimate the level expected by chance, we shift one series cyclically in time by at least $2 \times 10^4\,r_{\rm g}/c$, which keeps the variability of each series but removes their alignment. A correlation counts as significant if its magnitude exceeds that of 95\% of the shifted series. Searching a range of delays for the strongest correlation raises the value expected by chance alone. For such correlations, we therefore search each shifted series over the same delays and take the chance level from the largest correlation of each.

We measure the response of the tilt to the 74 flux eruptions of the MAD run in each radial shell of Section~\ref{sec:jet3dmethod}. For each eruption, we take the median tilt over the preceding $1000\,r_{\rm g}/c$ and average the change of the tilt from this median over the following $1000\,r_{\rm g}/c$. We then compare the mean of this change over all eruptions with that after random times (Section~\ref{sec:eruptions}). Within $35\,r_{\rm g}$ of the BH, the tilt increases after eruptions by 0.7--$1.8^\circ$ more than after random times. Farther out, no increase is detected. Within $20\,r_{\rm g}$, the increase is transient and peaks 300--$400\,r_{\rm g}/c$ after the maximum of $\phi_{\rm BH}$, which sets the later interval of the eruption test (Section~\ref{sec:eruptions}).

\subsection{Tilt of the Disk in the Initially SANE Run}

In the initially SANE run, the directions of both jets at 35--$175\,r_{\rm g}$ correlate with the axis of the disk at 10--$45\,r_{\rm g}$, with coefficients of 0.41--0.71 against chance levels of 0.18--0.31, in each of its accretion states. After the yearly average of $\phi_{\rm BH}$ first reaches 50, the inner disk tilts further from the spin axis when $\phi_{\rm BH}$ is lower (Figure~\ref{fig:disktilt}). At 5--$45\,r_{\rm g}$, its median tilt is about $6^\circ$ for $\phi_{\rm BH} = 20$--45 and about $2^\circ$ for $\phi_{\rm BH} \geq 55$. The lower values of $\phi_{\rm BH}$ occur mostly during the episode of the largest PA excursion, in which $\phi_{\rm BH}$ falls from 51 to 26 because the magnetic flux on the BH falls by 42\% and because $\langle \dot{M} \rangle$ rises by 35\%.

For the episode, we follow the disk and the jets farther out (Figure~\ref{fig:episode}), in snapshots $100\,r_{\rm g}/c$ apart between $t = 1.1$ and $1.6 \times 10^5\,r_{\rm g}/c$. Beyond $45\,r_{\rm g}$, we do not measure the rotation axis of the disk, but rather the normal to the plane in which its gas with $\sigma < 1$ is concentrated. Within $45\,r_{\rm g}$, where both are measured, this normal and the angular-momentum axis point within a median of $1^\circ$ of each other. Tilts larger than $4^\circ$ appear first in the inner disk, then in the approaching jet at 100--$150\,r_{\rm g}$, and only later in the disk at 50--$100\,r_{\rm g}$, as the lean of the jet grows. Between $t = 1.29 \times 10^5\,r_{\rm g}/c$ and $1.33 \times 10^5\,r_{\rm g}/c$, at 50--$100\,r_{\rm g}$, the disk is tilted by a median of about $9^\circ$, and both jets tilt with it.

\subsection{Rotation of the Tilt and the Lopsided Inner Disk}

Between consecutive snapshots, $25\,r_{\rm g}/c$ apart, the direction of the tilt of the jet base advances in the same direction as the disk rotates. At 10--$20\,r_{\rm g}$, it advances as fast as a Keplerian orbit at $19\,r_{\rm g}$ in the MAD run, and as fast as one at $57\,r_{\rm g}$ before and $44\,r_{\rm g}$ after $t = 1.15 \times 10^5\,r_{\rm g}/c$ in the initially SANE run.

The base of the jet also tends to lean away from the side of the inner disk with the highest total pressure (e.g., the snapshots of Figure~\ref{fig:lopsided}). We take the direction of highest total pressure to be the azimuth, about the spin axis, toward which $p_{\rm gas} + p_{\rm mag}$ is concentrated within $17.5^\circ$ of the equatorial plane at 10--$20\,r_{\rm g}$, and compare it with the azimuth toward which the jet base leans in the same shell. On average, the two directions lie $118^\circ$ apart in the MAD run and, in the initially SANE run, $129^\circ$ apart before and $168^\circ$ apart after $t = 1.15 \times 10^5\,r_{\rm g}/c$. Although weak, the lean away from the direction of highest pressure is significant, exceeding that in nearly all series shifted in time.

\makeatletter\def\raggedcolumn@sw#1#2{#1}\makeatother

\end{document}